\documentclass[sigconf,nonacm,balance=false]{acmart}

\usepackage{algorithm}
\usepackage{algpseudocode}
\usepackage{booktabs}
\BeforeBeginEnvironment{thebibliography}{\clearpage}

\begin{document}
\predisplaypenalty=0
\brokenpenalty=0
\raggedbottom

\title{GLI: Graph Learned Index for Dynamic Graph Search}

\author{Peng Tang}
\email{tang@hal.t.u-tokyo.ac.jp}
\affiliation{%
  \institution{The University of Tokyo}
  \city{Tokyo}
  \country{Japan}
}

\author{Yusuke Matsui}
\authornote{Corresponding author.}
\email{matsui@hal.t.u-tokyo.ac.jp}
\affiliation{%
  \institution{The University of Tokyo}
  \city{Tokyo}
  \country{Japan}
}

\renewcommand{\shortauthors}{Tang and Matsui}
\hypersetup{pdfauthor={Peng Tang and Yusuke Matsui},
  pdftitle={GLI: Graph Learned Index for Dynamic Graph Search}}

\begin{abstract}
Dynamic graph search combines property selection with traversal and ranking while vertices, edges, and properties change. Adjacency-oriented storage supports efficient neighbor lookup, but selective queries need additional access paths whose construction and maintenance can be costly. We present Graph Learned Index (GLI), which builds learned indexes for graph-wide selection and vertex-local edge filtering. Piecewise-linear models predict property-entry positions within each index to narrow lookup. Buffered changes remain searchable to keep results current as graph connections and values change. To support traversal and exact graph-distance $k$-nearest-neighbor ($k$NN) search, GLI uses element identifiers to connect property entries to current graph data in hybrid edge/vertex storage. Experiments on basic graphs, an LDBC property graph, and road networks show gains in selective search and index construction. GLI returns complete adjacency lists $1.45$--$3.24{\times}$ faster than AsterDB. It reduces LDBC edge-range and two-hop query latency by up to $118.6{\times}$ and $15.5{\times}$ relative to Neo4j. On the large USA road network, its graph-distance $k$NN index builds $27.4{\times}$ faster with $6.06{\times}$ lower peak memory use than KNN-Index.
\end{abstract}
\maketitle

\pagestyle{plain}
\thispagestyle{plain}
\begingroup\small\noindent\raggedright
\textbf{Artifact availability.}
The source code, data, and/or other artifacts have been made available at
\url{https://github.com/mrpandragon-tp/Graph-Learned-Index}.
\par\endgroup

\section{Introduction}
\label{sec:introduction}

\begin{figure}[tb]
  \centering
  \includegraphics[width=.92\linewidth]{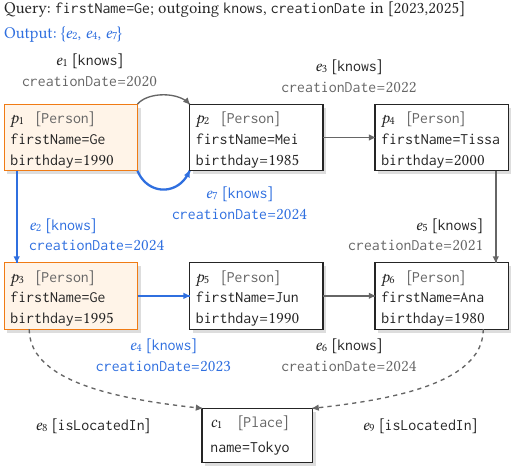}
  \caption{Query and output on a property graph. Orange marks selected people; blue marks returned edges. Brackets denote labels, and properties are shown as key--value pairs.}
  \Description{The top row contains Person vertices p1, p2, and p4; the middle row contains p3, p5, and p6; and Place vertex c1 sits below. Every Person vertex shows its identifier, bracketed label, firstName, and birthday. Each knows edge shows its identifier, label, and creationDate together on one side of the edge. Parallel edges e1 and e7 connect p1 to p2; e2 and e4 connect p1 to p3 to p5; e3 and e5 connect p2 to p4 to p6; and e6 connects p5 to p6. The query selects firstName Ge and outgoing knows edges with creationDate in 2023--2025. Orange vertices p1 and p3 are selected; blue edges e2, e4, and e7 are returned. Dashed isLocatedIn edges e8 and e9 connect p3 and p6 to c1, whose name is Tokyo.}
  \label{fig:property-graph}
\end{figure}

Dynamic graph search requires efficient access to both graph connections and property values. Queries combine selection with navigation~\cite{graphqueryfoundations}: they may select vertices by a property, follow their edges, and filter or rank the results. In Figure~\ref{fig:property-graph}, for example, a query returns \texttt{knows} edges created in 2023--2025 whose source is a person named \texttt{Ge}. It first locates these people, then filters their outgoing edges. Changes to vertices, edges, or properties can affect either step, so a graph index must support selective search while keeping its structure and results current.

Existing graph indexes trade selective-search speed against construction and maintenance cost. Aster~\cite{aster} balances adjacency reads and updates through edge/vertex hybrid storage; LSMGraph~\cite{lsmgraph} organizes adjacency in compact levels. These layouts access a given vertex's edges, but finding edges by property across the graph can require a full scan, even when few edges match. A+ indexes~\cite{aplusindexes} partition and sort adjacency by properties and maintain selected one- and two-hop access structures. For graph-distance $k$NN, KNN-Index~\cite{knnindex} precomputes nearest-neighbor results. These structures save query work but add state to build and maintain for particular query patterns. Frequent graph changes make this maintenance cost a central concern.

We therefore seek a compact access structure that accelerates selective search and supports fast updates. Learned indexes~\cite{learnedindex} use machine-learning models to predict where an entry lies in a sorted array. A traditional B-tree locates a range boundary by comparing keys along a root-to-leaf path; learned indexes instead direct lookup to an error window around the prediction. This can substantially accelerate queries. Later designs improve error control and update support: FITing-Tree~\cite{fittingtree} bounds local search with model errors, while ALEX~\cite{alex} adapts its models and layout to updates. In graphs, however, connectivity also determines the search scope: inserting an edge changes its endpoints' incident-edge sets even if existing property values stay unchanged. A learned graph index must therefore maintain these sets as well as its models.

We present \textbf{Graph Learned Index (GLI)} for dynamic graph search, with three connected designs.

\textbf{Design 1: Learn positions within graph-defined scopes.} For property selection, GLI first sorts property entries across the graph or within one vertex's incident edges. Piecewise-linear models predict positions in this order to accelerate lookup; entry identifiers then locate the corresponding vertices or edges.

\textbf{Design 2: Maintain graph data and models together.} GLI buffers index changes as graph elements or property values change; queries search these changes alongside existing entries until a batched merge incorporates them. Each model predicts positions within a contiguous group of entries, so merging reuses fits for unchanged groups and refits only affected groups.

\textbf{Design 3: Compose learned access with graph operations.} GLI combines property selection with traversal, edge filtering, and ranking. Its learned indexes accelerate vertex selection before following or filtering edges in LDBC property-and-relation queries~\cite{ldbc_snb_interactive}. They also accelerate candidate access before path evaluation in graph-distance $k$NN~\cite{knnindex}.

We evaluate GLI on basic graphs, LDBC property data, and road networks. Across DBLP, Twitch, and Wikipedia, GLI returns complete adjacency lists $1.45$--$3.24{\times}$ faster than AsterDB. On LDBC, it reduces edge-property query latency by up to $118.6{\times}$ and two-hop query latency by $15.5{\times}$ compared with Neo4j. For graph-distance $k$NN on USA, GLI builds its index $27.4{\times}$ faster than KNN-Index and updates the set of vertices that may be returned $99.8{\times}$ faster.

The rest of the paper is organized as follows. Section~2 defines data and queries. Sections~3 and~4 present the index structure, query processing, and maintenance. Section~5 evaluates GLI, followed by related work in Section~6 and conclusions in Section~7. Appendices~\ref{app:property}--\ref{app:complexity} give proofs, algorithm details, and cost analysis.

\section{Graph Data and Queries}
\label{sec:background}

In this section, we give mathematical definitions of the property graph, queries, and updates supported by GLI.

\subsection{Property Graph}
\label{sec:property-graph}

We use a directed property graph~\cite{propertygraph} with one label per~element:
\begin{equation}
  G=(V,E,\lambda,P),
  \label{eq:graph}
\end{equation}
where $V$ is the vertex set and $E$ is the edge set. Each element $x\in V\cup E$ has an identifier $i_x$, unique separately among vertices and edges. An edge $e=(i_e,u,v)$ has identifier $i_e$, source $u\in V$, and target $v\in V$; distinct edges may have the same endpoints. The label set $\mathcal L$ consists of strings that classify graph elements. Property keys form a string set $\mathcal K$, and property values form a set $\mathcal A$. The function $\lambda$ gives an element's label, and $P$ gives its value for a property key:
\begin{equation}
  \lambda:V\cup E\to\mathcal L,\qquad
  P:(V\cup E)\times\mathcal K\to\mathcal A\cup\{\bot\},
  \label{eq:graph-maps}
\end{equation}
where $\bot\notin\mathcal A$ denotes a missing property. For each element, a present key has exactly one value, such as text, a number, or a date.

For example, Figure~\ref{fig:property-graph} represents people and places as vertices, with $\lambda(p_1)=\texttt{Person}$ and $\lambda(c_1)=\texttt{Place}$. Edge labels distinguish knowing another person, $\lambda(e_1)=\texttt{knows}$, from living in a place, $\lambda(e_8)=\texttt{isLocatedIn}$. A vertex property describes $p_1$'s name, $P(p_1,\texttt{firstName})=\texttt{Ge}$. An edge property describes $e_1$'s creation date, $P(e_1,\texttt{creationDate})=2020$.

\subsection{Queries and Updates}
\label{sec:queries-changes}

We define property selection, bounded-hop traversal, incident-edge range selection, top-$k$ ranking, and its graph-distance $k$NN specialization, followed by graph updates. Section~\ref{sec:processing} follows this order.

\textbf{Property selection.} Let the scope $X\subseteq V\cup E$ consist of vertices or edges with the same label. Given a property key $a\in\mathcal K$ and requested values $Y\subseteq\mathcal A$ of one type, property selection returns
\begin{equation}
  f_{\mathrm p}(X,a,Y)=\{x\in X\mid P(x,a)\in Y\}.
  \label{eq:property-selection}
\end{equation}
Here, $Y$ is a singleton for equality or an inclusive interval for a numeric/date range. Missing properties do not match ($\bot\notin Y$). For the \texttt{Person} scope $X=\{p_1,\ldots,p_6\}$ in Figure~\ref{fig:property-graph},
\begin{equation}
  \begin{aligned}
    f_{\mathrm p}(X,\texttt{firstName},\{\texttt{Ge}\})&=\{p_1,p_3\},\\
    f_{\mathrm p}(X,\texttt{birthday},[1990,1995])&=\{p_1,p_3,p_5\}.
  \end{aligned}
  \label{eq:property-examples}
\end{equation}

\textbf{Bounded-hop traversal.} Let $S\subseteq V$ be the set of starting vertices from which traversal follows edges. Within one traversal query, all starting vertices must have the same vertex label, denoted $\ell_S\in\mathcal L$. A hop follows one edge with the requested edge label $\ell\in\mathcal L$. Let $d_{\ell}(S,v)$ count the fewest such edges needed to reach $v$ from any starting vertex, following incoming and outgoing edges, or equal $+\infty$ if unreachable. For integer hop limit $h\geq1$, bounded-hop traversal~returns
\begin{equation}
  f_{\mathrm n}(S,\ell,h)=\{v\in V\setminus S\mid d_{\ell}(S,v)\leq h,\ \lambda(v)=\ell_S\}.
  \label{eq:hop-query}
\end{equation}
This set excludes starting vertices and duplicates; it is empty when $S$ is empty. The \texttt{firstName} selection in Equation~\ref{eq:property-examples} supplies $S=\{p_1,p_3\}$ with $\ell_S=\texttt{Person}$, giving
\begin{equation}
  f_{\mathrm n}(S,\texttt{knows},2)=\{p_2,p_4,p_5,p_6\}.
  \label{eq:hop-examples}
\end{equation}

\textbf{Incident-edge range selection.} For vertex $v\in V$, edge label $\ell\in\mathcal L$, and direction $\delta\in\{+,-\}$, $E_{\ell}^\delta(v)\subseteq E$ contains $v$'s $\ell$-labeled outgoing ($+$) or incoming ($-$) edges. Given property key $a\in\mathcal K$ and value interval $Y\subseteq\mathcal A$, incident-edge range selection returns
\begin{equation}
  f_{\mathrm e}^{\delta}(v,\ell,a,Y)=f_{\mathrm p}(E_{\ell}^\delta(v),a,Y).
  \label{eq:incident-query}
\end{equation}
In Figure~\ref{fig:property-graph}, $E_{\texttt{knows}}^+(p_1)=\{e_1,e_2,e_7\}$. With $a=\texttt{creationDate}$, $Y=[2023,2025]$, and starting vertices $S=\{p_1,p_3\}$ selected by \texttt{firstName}=\texttt{Ge}, we obtain
\begin{equation}
  \begin{aligned}
    f_{\mathrm e}^+(p_1,\texttt{knows},a,Y)&=\{e_2,e_7\},\\
    \bigcup_{v\in S} f_{\mathrm e}^+(v,\texttt{knows},a,Y)&=\{e_2,e_4,e_7\}.
  \end{aligned}
  \label{eq:incident-examples}
\end{equation}
The second line is the introductory query's result.

\textbf{Top-$k$ ranking.} Some queries also require ranking the matching elements. The scope $X$ contains the vertices ($X\subseteq V$) or edges ($X\subseteq E$) to rank, such as the result of selection or traversal. A score function $\sigma:X\to\mathbb R$ assigns each element a comparable value; smaller scores rank first. For integer $k\geq1$, \mbox{top-$k$ ranking~\cite{topkprocessing} returns}
\begin{equation}
  f_{\mathrm k}(X,\sigma,k)=\operatorname{sort}(X,\sigma)[:k].
  \label{eq:ranked-query}
\end{equation}
Here, $\operatorname{sort}(X,\sigma)$ orders elements by increasing score, breaking ties by identifier; $[:k]$ takes the first $\min\{k,|X|\}$ elements. Ranking the two-hop result by birthday gives
\begin{equation}
  \begin{aligned}
    &X=f_{\mathrm n}(S,\texttt{knows},2),\quad \sigma(v)=P(v,\texttt{birthday}),\\
    &f_{\mathrm k}(X,\sigma,2)=(p_6,p_2).
  \end{aligned}
  \label{eq:ranked-example}
\end{equation}
\textbf{Graph-distance $k$NN.} This query ranks a specified set of vertices by shortest-path distance from a query vertex. Given query vertex $q\in V$ and nonnegative edge weights $w:E\to\mathbb R_{\geq0}$, let $\Pi(q,v)$ be the set of all directed paths from $q$ to $v\in V$. The \emph{graph distance} is the minimum path cost:
\begin{equation}
  d_G(q,v)=\min_{\pi\in\Pi(q,v)}\sum_{e\in\pi}w(e).
  \label{eq:graph-distance}
\end{equation}
We set $d_G(q,v)=+\infty$ when $\Pi(q,v)$ is empty. The query scope $\mathcal O\subseteq V$ is the set of vertices that may be returned, such as restaurant vertices in a road network. For integer $k\geq1$, the query returns
\begin{equation}
  f_{\mathrm{nn}}(\mathcal O,q,k)
  =f_{\mathrm k}\bigl(\{o\in\mathcal O\mid d_G(q,o)<\infty\},\ d_G(q,\cdot),\ k\bigr).
  \label{eq:knn-query}
\end{equation}
Here $d_G(q,\cdot)$ scores each reachable vertex by its distance from $q$. Vertices outside $\mathcal O$ may lie on the paths but cannot be returned. Equation~\ref{eq:knn-query} returns up to $k$ reachable vertices in $\mathcal O$, in distance--identifier order, or an empty sequence if none is reachable.

\textbf{Updates.} Graph structural updates insert or delete a vertex $v$ or an edge $e=(i_e,u,v)$. Insertions supply fresh identifiers, labels, and properties. For an edge insertion, the endpoints $u,v$ must already belong to $V$. A property update supplies $x\in V\cup E$, property key $a\in\mathcal K$, and value $y\in\mathcal A\cup\{\bot\}$:
\begin{equation}
  \begin{aligned}
    &V'=V\cup\{v\}\quad\text{or}\quad V\setminus\{v\},\\
    &E'=E\cup\{e\}\quad\text{or}\quad E\setminus\{e\},\\
    &P'(x,a)=y.
  \end{aligned}
  \label{eq:updates}
\end{equation}
Here, $V'$, $E'$, and $P'$ are the updated vertex set, edge set, and property function. Setting $y=\bot$ removes the property. Deletions name existing elements; deleting a vertex also removes its incident edges. Queries reflect preceding completed updates; Section~\ref{sec:maintenance} explains how GLI maintains its index to provide these results.

\section{GLI Index Structure}
\label{sec:structure}

In this section, we introduce the graph storage and property indexes of our proposed GLI. We then describe how to construct these structures from a property graph.

\subsection{Graph Records and Property Indexes}
\label{sec:hybrid-storage}

\begin{figure}[tb]
  \centering
  \includegraphics[width=\linewidth]{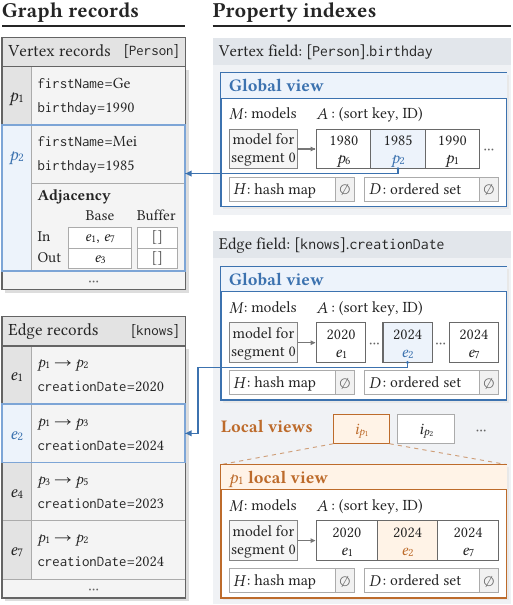}
  \caption{Graph records and property indexes. Each indexed field has a global view; the edge field also has vertex-local views. Vertex $p_2$'s record shows adjacency bases and insertion buffers. Blue arrows connect indexed identifiers to highlighted records. Figures~2--6 use $x$ for identifier $i_x$ in index entries, adjacency arrays, and $H$ keys.}
  \Description{Separate gray banks on the left hold vertex and edge records. Person records p1 and p2 show firstName and birthday. The expanded p2 record also shows incoming edge identifiers e1 and e7 and outgoing identifier e3 in its adjacency bases, with empty insertion buffers. The knows edge records e1, e2, e4, and e7 show endpoints and creationDate. On the right, [Person].birthday and [knows].creationDate each have a blue global view. The edge field also has local views accessed by vertex identifier, with p1's view expanded below. Its base contains (2020,e1), (2024,e2), and (2024,e7). Every view contains a base array A of sort keys paired with identifiers, its own collection M of position models, a latest-change hash map H, and an ordered set D of live pending entries. The illustrated H and D are empty. Two blue arrows connect global entries for p2 and e2 to their current records, outlined in pale blue. Ellipses indicate omitted records and entries.}
  \label{fig:index-structure}
\end{figure}

GLI stores vertex and edge records in separate, identifier-addressed collections (Figure~\ref{fig:index-structure}). A \emph{record} represents one graph element and stores its label, current properties, and live/deleted state. Edge records also store source and target vertex identifiers and, for weighted graphs, the edge weight $w(e)$. One record per element lets different access paths read the same current data.

Our graph storage in Figure~\ref{fig:index-structure} uses an LSM-style~\cite{oneil1996lsm} edge/vertex hybrid layout similar to AsterDB~\cite{aster}. Each vertex record keeps incoming and outgoing edge identifiers in adjacency base arrays and insertion buffers; the edge data remains in separate edge records. The insertion buffers avoid rewriting the adjacency bases on every edge insertion; Section~\ref{sec:maintenance} describes their merging.

Graph storage provides access by identifier or connectivity, but property selection needs access by value. Without a suitable property index, selecting over scope $X$ requires $\Theta(|X|)$ value checks. GLI therefore groups the values to index by a \emph{property field}, specified as $[\text{kind},\text{label},\text{key},\text{type}]$. The kind distinguishes vertices from edges; the label is their common $\lambda(x)\in\mathcal L$. The key is the property name, and the type is its data type, such as text or date. For example, $[\text{edge},\allowbreak\texttt{knows},\allowbreak\texttt{creationDate},\allowbreak\text{date}]$ selects creation dates of \texttt{knows} edges. Figure~\ref{fig:index-structure} abbreviates this field as \texttt{[knows].}\allowbreak\texttt{creationDate} and also shows \texttt{[Person].}\allowbreak\texttt{birthday}.

GLI creates a \emph{property index} for each selected field. The index organizes values in \emph{views}, stored index containers for particular sets of graph elements. Every property index has a \emph{global view}, indexing all graph elements with a value in that field. This supports graph-wide property selection: the global \nolinkurl{[Person].birthday} view searches birth dates across \texttt{Person} vertices.

Once a query has selected or reached a vertex, it may filter that vertex's incident edges. For this purpose, an edge property's index can also contain \emph{local views}, each indexing values on one vertex's incoming and outgoing edges. A dictionary keyed by vertex identifier locates these views. In Figure~\ref{fig:index-structure}, $i_{p_1}$ locates the local \texttt{[knows].}\allowbreak\texttt{creationDate} view for $e_1,e_2,e_7$, a subset of the global view's $e_1$--$e_7$. GLI builds local views according to query needs and adds views incrementally as vertices acquire matching edges.

To accelerate lookup within a view, GLI uses position models: functions that predict where indexed values occur in a sorted array. These models require ordered entries with numeric inputs. GLI therefore maps each indexed property value to a number $c\in\mathbb R$, used as its sort key. A numeric value is its own sort key; a date uses an order-preserving numeric representation (the year in our example). Textual equality uses the hash of the property value, with exact value checks on retrieved records. The original value stays in its graph record; an index entry stores only $(c,i_x)$. For example, $e_2$'s \texttt{creationDate} gives $c=2024$. Entries $(2024,i_{e_2})$ in the global view and $p_1$'s local view refer to the same $e_2$ record.

Each global or local view has its own structure $W=(A,M,H,D)$. The base array $A$ stores entries $(c,i_x)$ sorted by sort key $c$ and then identifier $i_x$. The collection $M$ contains one position model for each contiguous segment of $A$. Each model maps a sort key to a position within its segment (Section~\ref{sec:learned-organization}). To keep recent changes searchable without rebuilding $A$ after every update, the view also keeps a hash map $H$ and an ordered set $D$. The hash map $H$ maps each changed identifier to its latest sort key $c$, or to $\bot$ if its entry is removed from this view. Queries use $H$ to suppress outdated base entries; $\operatorname{dom}(H)$ denotes the changed identifiers. The ordered set $D$ stores live pending entries in $(c,i_x)$ order, at most one per identifier, so queries can search new values by sort key. Initially, $H=D=\varnothing$; Section~\ref{sec:maintenance} describes pending changes and base merging.

\subsection{Learned Property Organization}
\label{sec:learned-organization}

\begin{figure}[tb]
  \centering
  \includegraphics[width=.72\linewidth]{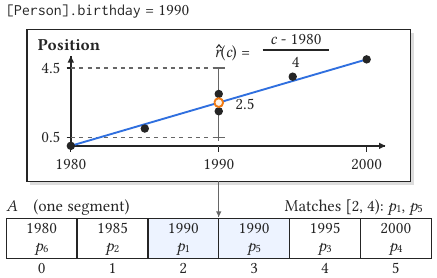}
  \caption{One model segment over the six-entry base array $A$. Dashed guides show the stored error interval at sort key 1990; shaded entries are the exact matches.}
  \Description{The local-position model r-hat(c) equals (c minus 1980) divided by four and predicts 2.5 for sort key 1990. A vertical error bar spans positions 0.5 to 4.5, with dashed guides to the vertical axis. Filled points pair stored sort keys with positions; the open point shows the prediction. The base array A below is one segment of length six with offset zero. Its shaded entries p1 and p5 form the exact-match interval [2,4); indices zero through five appear below the cells.}
  \label{fig:property-model}
\end{figure}

Ordering the base array $A$ makes range lookup possible, but ordinary binary search still needs $O(\log(1+|A|))$ comparisons per boundary. The position models $M$ narrow this search: GLI locates the segment for the requested sort key $c$, uses that segment's model to predict a position, then checks and refines the prediction (Section~\ref{sec:learned-access}). Equal values remain separate entries ordered by identifier. Figure~\ref{fig:property-model} shows the six-entry base array $A$ of the global \texttt{[Person].\allowbreak birthday} view, with unequal sort-key gaps and repeated values.

GLI uses piecewise-linear regression (PLR) to predict positions, following the bounded local-search principle of FITing-Tree~\cite{fittingtree} and the PGM-index~\cite{pgmindex}. It divides the base array $A$ into contiguous segments with a configured maximum entry count and stores one model per segment in $M$. When $|A|$ exceeds this limit, multiple models fit local distributions of sort keys. Within a segment of length $L$, $c_j\in\mathbb R$ is the stored sort key at local position $j=0,\ldots,L-1$. For sort key $c\in\mathbb R$, the model predicts a real-valued local position:
\begin{equation}
  \widehat r(c)=m(c-c_0).
  \label{eq:position-model}
\end{equation}
The slope is $m=(L-1)/(c_{L-1}-c_0)$ if the first and last sort keys differ; otherwise, $m=0$. GLI stores the integer error bound
\begin{equation}
  \varepsilon=1+\left\lceil\max_{0\leq j<L}|j-\widehat r(c_j)|\right\rceil.
  \label{eq:stored-error}
\end{equation}
The ceiling bounds the largest residual, and $+1$ allows for rounding a prediction down to an integer, keeping each stored entry's position within the error window. Each segment also stores its length $L$, last sort key, and base offset $b$ (the segment's starting position in base array $A$). Adding $b$ to the local prediction gives the \mbox{base position $b+\widehat r(c)$}.

Figure~\ref{fig:property-model}'s six-entry base array $A$ illustrates prediction within a single segment, where $L=6$ and $b=0$. Using birth years as sort keys gives $m=1/4$. The two entries for 1990 occupy positions 2 and 3, while the prediction is $2.5$. The maximum residual is $0.5$, giving $\varepsilon=2$. Section~\ref{sec:learned-access} refines this prediction to locate exact matches.

\subsection{Construction and Cost}
\label{sec:construction}

We construct graph storage and property indexes with Algorithm~\ref{alg:build} from input graph $G$ and configuration $\mathcal F$, which lists the indexed fields and edge fields needing local views. Lines~1--2 create records and adjacency base arrays. For each field, lines~3--11 create its global and needed local views, extract entries from records, sort each base array $A$, and fit its position models $M$.

\begin{algorithm}[tb]
  \caption{BuildGLI$(G,\mathcal F)$}
  \label{alg:build}
  \small
  \begin{algorithmic}[1]
    \Require Input graph $G$, field configuration $\mathcal F$
    \State Create vertex and edge records from $G$
    \State Build adjacency base arrays and empty adjacency insertion buffers
    \For{each property field in $\mathcal F$}
      \State Create its global view and needed local views
      \For{each created view $W=(A,M,H,D)$}
        \State $A\gets$ extract $(c,i_x)$ from records covered by $W$
        \State Sort $A$ by $(c,i_x)$
        \State $M\gets$ fit contiguous base segments
        \State $H\gets\varnothing$; $D\gets\varnothing$
      \EndFor
    \EndFor
    \State \Return graph storage and property indexes
  \end{algorithmic}
\end{algorithm}

Entries in global and local views store only sort keys and identifiers, not copies of graph records. Let $\mathcal W$ collect these views and $N$ count the stored records, adjacency references, and entries. With two adjacency references per edge (incoming and outgoing),
\begin{equation}
  N=|V|+3|E|+\sum_{(A,M,H,D)\in\mathcal W}|A|.
  \label{eq:index-size}
\end{equation}
With fixed fields and bounded-size values, sorting arrays of total length at most $N$ takes $O(N\log N)$ time; model fitting scans each segment once in $O(N)$ total time. Constructing this graph storage and its property indexes therefore uses expected $O(N\log N)$ time and $O(N)$ space.

\section{Query Processing and Maintenance}
\label{sec:processing}

We follow the operation order in Section~\ref{sec:queries-changes}. Learned property selection supplies starting vertices for traversal; local views filter edges at a given vertex. Section~\ref{sec:ranked-search} explains ranking and exact graph-distance evaluation; Section~\ref{sec:guided-access} supplies learned candidate access for graph-distance $k$NN. We then describe updates to graph storage and property indexes.

\subsection{Learned Property Selection}
\label{sec:learned-access}

Recall that $f_{\mathrm p}(X,a,Y)$ in Equation~\ref{eq:property-selection} takes a same-label vertex or edge scope $X$, property key $a\in\mathcal K$, and requested values $Y\subseteq\mathcal A$ of one type. These inputs identify the field $[\text{kind},\text{label},a,\text{type}]$. For an indexed field, graph-wide selection uses its global view $W=(A,M,H,D)$; Section~\ref{sec:incident-access} uses a configured local view for a given vertex's edges. In either case, $W$ indexes the field's values within $X$, possibly together with values outside $X$. Algorithm~\ref{alg:property-access} takes $G,W,X,a,Y$ and returns the matching element set $R$. An empty $X$ returns no matches.

\textbf{Locating boundaries.} Line~1 maps $Y$ to an inclusive sort-key interval $[c_{\mathrm{lo}},c_{\mathrm{hi}}]$, with equal endpoints for equality. Entries in this range are contiguous in base array $A$. Lines~2--3 separately locate the first position with sort key at least $c_{\mathrm{lo}}$ and the first with sort key greater than $c_{\mathrm{hi}}$. For each input boundary $c\in\mathbb R$, GLI binary-searches the model collection $M$ for the first segment whose last sort key is at least $c$. Using its model $\widehat r$, length $L$, and offset $b$, GLI predicts an integer position in $A$:
\begin{equation}
  p(c)=b+\left\lfloor\min\{L-1,\max\{0,\widehat r(c)\}\}\right\rfloor.
  \label{eq:predicted-position}
\end{equation}
The prediction is clamped to the segment, rounded down, and shifted by $b$. With stored error $\varepsilon$, the initial probe span in $A$ is
\begin{equation}
  \bigl[\max\{0,p(c)-\varepsilon-2\},\ \min\{|A|,p(c)+\varepsilon+3\}\bigr).
  \label{eq:prediction-window}
\end{equation}
Stored error $\varepsilon$ includes rounding slack; two extra positions give an initial margin between stored sort keys. The extra one at the right makes the span half-open, excluding its right endpoint. The checks below expand an insufficient span. An empty $A$ returns position 0; boundaries beyond its sort-key range return 0 or $|A|$. For Figure~\ref{fig:property-model}'s 1990 query, $p(1990)=2$ and $\varepsilon=2$ give the probe $[0,6)$. Refinement gives exact boundaries $r_{\mathrm{lo}}=2$ and $r_{\mathrm{hi}}=4$, so only the two matches in $[2,4)$ are subsequently scanned.

The stored error bounds prediction at stored entries, but a requested boundary can lie between their sort keys or beyond a run of equal keys. GLI checks the entries just outside the probe to confirm coverage. For a lower boundary, the preceding entry, if present, must have sort key $<c$, and the entry at the excluded right endpoint, if present, must have sort key $\geq c$. Upper-boundary tests use $\leq c$ and $>c$. A failed test doubles the radius around $p(c)$, up to the full array $A$; binary search within the checked span then finds the exact boundary. This handles unseen values and equal-key runs across segments.

The selected view's collection $M$ contains one small linear model per segment of base array $A$, so $|M|$ counts the segment models. For a checked probe spanning $s$ entries, model selection takes $O(\log(1+|M|))$ time, prediction $O(1)$, and expansion plus refinement $O(\log(1+s))$. Binary search over the full base array $A$ takes $O(\log(1+|A|))$ per boundary. A small model collection and narrow probe reduce this boundary-location work; the worst case remains $O(\log(1+|A|))$ when the probe expands across $A$.

\textbf{Reading current matches.} Once the boundaries are known, lines~4--9 scan the interval in base array $A$, using hash map $H$ to suppress outdated entries for changed or deleted elements. Lines~10--13 scan new and updated entries in the same sort-key range of ordered set $D$. After retrieving graph element $x$'s record by identifier $i_x$, GLI checks $x\in X$ and $P(x,a)\in Y$ to resolve hash collisions and exclude deleted or out-of-scope elements. \mbox{Thus Algorithm~\ref{alg:property-access} returns}
\begin{equation}
  R=f_{\mathrm p}(X,a,Y)=\{x\in X\mid P(x,a)\in Y\}.
  \label{eq:property-result-ids}
\end{equation}

\begin{algorithm}[tb]
  \caption{PropertyAccess$(G,W,X,a,Y)$}
  \label{alg:property-access}
  \small
  \begin{algorithmic}[1]
    \Require $G$, selected view $W=(A,M,H,D)$, inputs $X,a,Y$
    \State $[c_{\mathrm{lo}},c_{\mathrm{hi}}]\gets$ sort-key range for $Y$; $R\gets\varnothing$
    \State $r_{\mathrm{lo}}\gets$ learned lower boundary of $c_{\mathrm{lo}}$ in $A$
    \State $r_{\mathrm{hi}}\gets$ learned upper boundary of $c_{\mathrm{hi}}$ in $A$
    \For{each $(c,i_x)$ in $A$ at positions $[r_{\mathrm{lo}},r_{\mathrm{hi}})$}
      \If{$i_x\notin\operatorname{dom}(H)$}
        \State Read $i_x$'s record for its graph element $x$
        \State \textbf{if} $x\in X$ and $P(x,a)\in Y$ \textbf{then} add $x$ to $R$
      \EndIf
    \EndFor
    \For{each $(c,i_x)\in D$ with $c_{\mathrm{lo}}\leq c\leq c_{\mathrm{hi}}$}
      \State Read $i_x$'s record for its graph element $x$
      \State \textbf{if} $x\in X$ and $P(x,a)\in Y$ \textbf{then} add $x$ to $R$
    \EndFor
    \State \Return $R$
  \end{algorithmic}
\end{algorithm}

The complete query adds a range lookup in $D$ and scans in $A$ and $D$. Let $n_{\mathrm{scan}}$ count these scanned entries, including rejected ones. Taking $s$ as the larger of the two checked probe widths, expected cost is $O(\log(1+|M|)+\log(1+s)+\log(1+|D|)+n_{\mathrm{scan}})$ with constant-time record, scope, and hash-map checks. The worst-case bound is $O(\log(1+|A|+|D|)+n_{\mathrm{scan}})$.

\subsection{Bounded-Hop Traversal}
\label{sec:composition}

Bounded-hop traversal $f_{\mathrm n}(S,\ell,h)$ in Equation~\ref{eq:hop-query} takes starting vertices $S\subseteq V$ with the same label $\ell_S$, an edge label $\ell\in\mathcal L$, and an integer hop limit $h\geq1$. GLI can obtain $S=f_{\mathrm p}(X,a,Y)$ through Algorithm~\ref{alg:property-access} for a vertex scope $X\subseteq V$, avoiding a scan of all vertices to find starting vertices. GLI then follows their incident edges using the vertex records described in Section~\ref{sec:hybrid-storage}. Learning accelerates the initial selection; traversal expands from the resulting vertices.

Let the frontier $F_j\subseteq V$ contain vertices first reached after $j$ hops and $T_j\subseteq V$ all vertices visited so far, with $F_0=T_0=S$. For $v\in V$, $\mathrm{Adj}_{\ell}(v)\subseteq V$ denotes its current neighbors along incoming and outgoing edges labeled $\ell$. We expand the frontier by
\begin{equation}
  \begin{aligned}
    F_{j+1}&=\left(\bigcup_{v\in F_j}\mathrm{Adj}_{\ell}(v)\right)\setminus T_j,\\
    T_{j+1}&=T_j\cup F_{j+1},\qquad 0\leq j<h.
  \end{aligned}
  \label{eq:hop-expansion}
\end{equation}
Removing visited vertices prevents repeated expansion through cycles or paths to the same neighbor. Each adjacency read scans the vertex's adjacency base arrays and insertion buffers, checking the edge records for labels, live state, and endpoints. With constant-time record and visited-set checks, traversal cost is linear in visited vertices and scanned edge identifiers, including rejected identifiers; obtaining $S$ adds the selection cost. After $h$ steps, Equation~\ref{eq:hop-query} returns vertices in $T_h\setminus S$ labeled $\ell_S$. In Figure~\ref{fig:property-graph}, learned selection gives $F_0=\{p_1,p_3\}$; traversal gives $F_1=\{p_2,p_5\}$, then $F_2=\{p_4,p_6\}$.

\subsection{Learned Incident-Edge Range Selection}
\label{sec:incident-access}

After selecting or reaching a vertex, a query may filter its incident edges by value. Given vertex $v\in V$, edge label $\ell\in\mathcal L$, property key $a\in\mathcal K$, value interval $Y\subseteq\mathcal A$, and direction $\delta\in\{+,-\}$, GLI evaluates $f_{\mathrm e}^{\delta}(v,\ell,a,Y)$ from Equation~\ref{eq:incident-query}. The label, property key, and value type select an edge field. When local indexing is configured for this field, vertex identifier $i_v$ locates its local view $W$; no matching incident edges gives an empty result. Algorithm~\ref{alg:property-access} uses this view's models $M$ to locate boundaries in $A$ and reads pending matches from $D$. Since the view includes incoming and outgoing edges, record checks enforce $X=E_{\ell}^\delta(v)$ using endpoints and labels. The result is the matching edge set, obtained without first listing all incident edges.

An adjacency scan tests every incident edge. In contrast, GLI's local view pays the boundary-search and range-scan cost of Section~\ref{sec:learned-access} on this vertex's entries. For example, with no pending changes, a range containing 10 of $10^4$ indexed incident edges requires ten record checks after boundary lookup, rather than $10^4$ edge checks.

\subsection{Top-\texorpdfstring{$k$}{k} Ranking}
\label{sec:ranked-search}

Property selection or bounded-hop traversal can supply a scope $X$ of vertices or edges for $f_{\mathrm k}(X,\sigma,k)$ (Equation~\ref{eq:ranked-query}). Given the score function $\sigma:X\to\mathbb R$ and integer $k\geq1$, GLI evaluates scores, orders elements by score then identifier, and returns the first $\min\{k,|X|\}$ elements. For a numeric or date property present on every element in $X$, scores come from current records using the numeric representation in Section~\ref{sec:hybrid-storage}. In Equation~\ref{eq:ranked-example}, reading birthdays for the two-hop result gives $(p_6,p_2)$ as the top-2 answer.

\textbf{Ranking by graph distance.} The query $f_{\mathrm{nn}}(\mathcal O,q,k)$ in Equation~\ref{eq:knn-query} takes the vertex set $\mathcal O\subseteq V$ that may be returned, query vertex $q\in V$, and integer $k\geq1$. Its score $d_G(q,o)$ for $o\in\mathcal O$ requires path exploration on the current graph with nonnegative edge weights. Rather than evaluate every vertex immediately, GLI incrementally selects vertices in $\mathcal O$ for exact distance evaluation; we call these vertices candidates. Let $C\subseteq\mathcal O$ contain the vertices accessed so far; an empty $\mathcal O$ returns an empty sequence.

ExactTopK$(G,q,C,k)$ computes current graph distances to $C$, returning up to $k$ reachable vertices and their distances in distance--identifier order. Paths use the full graph and may pass outside $C$ or $\mathcal O$. GLI uses one-to-many Dijkstra search~\cite{dijkstra1959}, or A*~\cite{hart1968formal} and ALT~\cite{alt2005} to accelerate exact evaluation when their bounds are valid. ALT caches distances to reference vertices called landmarks. This auxiliary distance information depends on edges and weights; we call it topology-dependent state. Invalid state requires current-graph Dijkstra until rebuilding (Section~\ref{sec:maintenance}).

\textbf{Completing the answer.} GLI uses branch-and-bound~\cite{roussopoulos1995nn} to decide whether more candidates are needed. Let $\tau$ be the $k$th smallest finite distance found in $C$, or $+\infty$ if fewer than $k$ vertices are reachable. If $\eta$ is a lower bound on the distance to every unseen vertex in $\mathcal O\setminus C$, the answer is complete when
\begin{equation}
  \eta>\tau.
  \label{eq:safe-stop}
\end{equation}
Strict inequality preserves identifier-based ties. The query also finishes after evaluating all of $\mathcal O$.

\begin{figure}[tb]
  \centering
  \includegraphics[width=.70\linewidth]{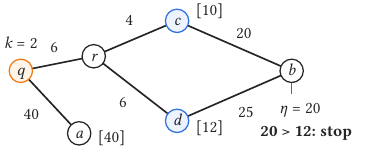}
  \caption{Top-2 search over $\mathcal O=\{a,b,c,d\}$, with intermediate vertex $r$. Undirected edges represent equal-weight connections in both directions. Numbers on edges are weights; brackets give distances from $q$.}
  \Description{A graph has query vertex q, intermediate vertex r, and vertices a, b, c, and d in the set O of possible results. Each undirected edge represents equal-weight connections in both directions. Vertex r connects q to c and d but is outside O. The edges q-r, r-c, r-d, q-a, c-b, and d-b have weights 6, 4, 6, 40, 20, and 25. Accessed vertices a, c, and d have distances 40, 10, and 12. Any path to the remaining vertex b costs at least 20, exceeding the current threshold 12. The shaded vertices c and d are the answer.}
  \label{fig:ranked-search}
\end{figure}

In Figure~\ref{fig:ranked-search}, accessing $a,c,d$ gives distances 40, 10, 12, hence result $(c,d)$ and $\tau=12$. Paths to $c,d$ pass through $r\notin\mathcal O$, which cannot be an answer. Entering the remaining vertex $b$ costs at least 20, so the bound $\eta=20>12$ completes the answer. This illustrates what incremental search needs: candidate vertices and a lower bound for those not yet accessed. The next subsection explains how GLI uses vertex properties to obtain these candidates and bounds.

\subsection{Learned Candidate Access}
\label{sec:guided-access}

For graph-distance $k$NN, vertex properties that give a lower bound on path cost can guide GLI's candidate access before exact evaluation (Section~\ref{sec:ranked-search}), even when they are not result predicates. For example, in road-network $k$NN~\cite{knnindex}, two numeric vertex properties give coordinates $z:V\to\mathbb R^2$ in a common coordinate system. Coordinate proximity gives a lower bound if a nonnegative factor $\gamma$ satisfies
\begin{equation}
  w(e)\geq\gamma\,\|z(u)-z(v)\|_2
  \quad\text{for }e=(i_e,u,v)\in E.
  \label{eq:edge-bound}
\end{equation}
The minimum weight-to-length ratio over edges with positive geometric length provides a valid $\gamma$; zero is always valid. Summing Equation~\ref{eq:edge-bound} along a path and applying the triangle inequality bounds graph distance below by scaled Euclidean distance.

GLI can therefore access nearby vertices first, using an axis-aligned square $Q\subseteq\mathbb R^2$ centered at $z(q)$ with half-width $\rho>0$. Once all vertices in $\mathcal O$ inside $Q$ have been accessed, every unseen $o\in\mathcal O\setminus C$ lies outside $Q$, so
\begin{equation}
  d_G(q,o)\geq\gamma\,\|z(q)-z(o)\|_2\geq\gamma\rho=\eta.
  \label{eq:spatial-bound}
\end{equation}
This supplies the lower bound for Equation~\ref{eq:safe-stop}. Finding $k$ candidates alone is insufficient: their $k$th path distance $\tau$ must be smaller than $\gamma\rho$. Otherwise, GLI enlarges $Q$ and reevaluates the enlarged candidate set. The square selects candidates, not the paths used to evaluate them: those paths may leave $Q$.

\begin{figure}[tb]
  \centering
  \includegraphics[width=.77\linewidth]{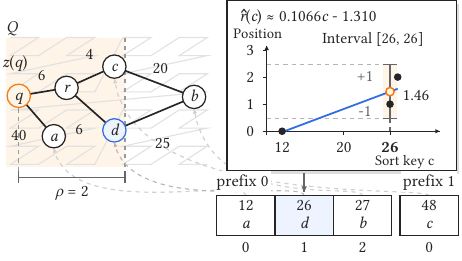}
\caption{Learned access with one-bit Morton prefixes. Shading shows part of $Q$; the faint Z-order is schematic. Interval $[26,26]$ probes positions $[0,2]$ in prefix 0 and retains $d$; other intervals retrieve $a,c$.}
\Description{The graph preserves Figure 4's layout, weights, and bidirectional connections, with a faint schematic Z-order motif behind it. Shading shows part of square Q centered at z(q), with half-width 2. It contains a, c, and d. The example coordinates are q=(2.2,3.65), r=(3.1,3.8), a=(2.86,2.89), c=(4,4.2), d=(4,3), and b=(5.5,3.63); these satisfy the edge bound with gamma=4. Coordinate floors produce the Morton sort keys. One-bit prefixes 0 and 1 cover sort keys 0-31 and 32-63. One illustrated query interval, [26,26], uses the prefix-0 model fitted to sort keys and positions (12,0), (26,1), and (27,2). Its prediction is about 1.46 at sort key 26. Stored error offsets +1 and -1 yield the inclusive probe [0,2] after outward rounding and clipping. Exact sort-key checks retain d and reject b, whose key is 27. Other intervals retrieve a and c. Entry 48-c belongs to prefix 1 at local position 0. Axes say Position and Sort key c to distinguish them from graph vertices. Faint dashed links connect entries to their vertices.}
  \label{fig:guided-access}
\end{figure}

\textbf{Indexing the candidate vertices.} Retrieving vertices in $\mathcal O$ inside $Q$ calls for the same learned-access steps as Figure~\ref{fig:index-structure}: order entries by sort key, predict positions, and use identifiers to read current records. GLI maintains a \emph{candidate index} over the coordinate properties of vertices in a chosen query scope $\mathcal O$. Its entries $(c,i_o)$ reference the same vertex records for $o\in\mathcal O$. GLI maps paired coordinates to an integer grid and interleaves their bits into a Morton sort key $c$~\cite{morton1966}. In our illustration, the horizontal coordinate supplies even-position bits; the vertical coordinate supplies odd-position bits. Thus vertex $d$ at $(4,3)=(100_2,011_2)$ has sort key $011010_2=26$. A \emph{Morton-prefix partition} groups entries with the same leading bits, adding a level above the fitted segments. In Figure~\ref{fig:guided-access}, prefix 0 contains $a,d,b$ (sort keys 0--31), and prefix 1 contains vertex $c$ (32--63).

Each partition has its own base array and position models, corresponding to $A,M$ in Figure~\ref{fig:index-structure}. Insertions/deletions are buffered across partitions. Global/local views fit the first and last entries of each segment; the candidate index fits all segment entries and splits by error as well as length to adapt to uneven sort-key distributions. Within a segment of length $L$, $c_j$ is the sort key at local position $j=0,\ldots,L-1$. GLI fits slope $m$ and intercept $\beta$ of $\widehat r(c)=mc+\beta$ by minimizing squared position error:
\begin{equation}
  \min_{m,\,\beta}\sum_{j=0}^{L-1}
       \bigl(j-(mc_j+\beta)\bigr)^2.
  \label{eq:candidate-fit}
\end{equation}
When all sort keys are equal, GLI sets $m=0$ and predicts the mean local position; otherwise, sorting entries by sort key $c$ gives a nonnegative fitted slope. The segment stores separate integer errors for overprediction and underprediction:
\begin{equation}
  \begin{aligned}
    \varepsilon_{L}&=\left\lceil\max_j\max\{0,\widehat r(c_j)-j\}\right\rceil,\\
    \varepsilon_{R}&=\left\lceil\max_j\max\{0,j-\widehat r(c_j)\}\right\rceil.
  \end{aligned}
  \label{eq:candidate-errors}
\end{equation}
Separate errors avoid padding both sides by the larger residual. GLI bisects a segment whose length exceeds $L_{\max}$ or whose error span $\varepsilon_L+\varepsilon_R+1$ exceeds the error-span threshold $\varepsilon_{\max}$. Splitting stops at length $L\leq L_{\min}$. Section~\ref{sec:exp-ablation} reports settings and sensitivity to $\varepsilon_{\max}$ and $L_{\min}$.

\textbf{Accessing a candidate range.} Given the vertex set $\mathcal O$ and square $Q$, AccessCandidates$(\mathcal O,Q)$ returns $\{o\in\mathcal O\mid z(o)\in Q\}$ using this candidate index. It maps $Q$ to disjoint covering intervals of Morton sort keys, skips partitions outside them, and uses position models within the remaining segments. For an interval $[c_{\mathrm{lo}},c_{\mathrm{hi}}]$ overlapping a segment, it probes the inclusive local span
\begin{equation}
  \left[\left\lfloor\widehat r(c_{\mathrm{lo}})\right\rfloor-\varepsilon_{L},\quad
        \left\lceil\widehat r(c_{\mathrm{hi}})\right\rceil+\varepsilon_{R}\right],
  \label{eq:candidate-span}
\end{equation}
clipped to $[0,L-1]$ and shifted by offset $b$ within the partition's array. The fitted slope is nonnegative, so Equation~\ref{eq:candidate-errors} places every stored entry in the interval inside this span. Exact sort-key boundary search removes extra entries from the probe; original-coordinate checks remove vertices outside $Q$. A fully covered partition is read directly. The query also includes buffered additions to $\mathcal O$ and excludes vertices removed from $\mathcal O$. Returned vertices are accessed by identifier, as in property selection.

Figure~\ref{fig:guided-access} continues Figure~\ref{fig:ranked-search}'s example with coordinates satisfying Equation~\ref{eq:edge-bound} for $\gamma=4$. The square with half-width 2 contains $a,c,d$ but gives an outside bound of only 8, below $\tau=12$. At half-width $3.1$, it still excludes $b$ and raises the bound to $12.4$, completing the same answer $(c,d)$. Vertex $a$ is accessed early, yet its path cost of 40 excludes it.

\textbf{Range expansion.} GLI estimates the initial square's area $4\rho^2$ from $k$, $|\mathcal O|$, and the graph's coordinate extent. A configured \emph{candidate multiplier} sets the target count as a multiple of $k$. Under a uniform-density estimate, this count divided by $|\mathcal O|$, capped at one, gives the area fraction of the smallest axis-aligned square enclosing all coordinates. A positive minimum half-width avoids a degenerate range. Thus $q$ determines the center, while $k$ and the density of vertices in $\mathcal O$ determine the initial size.

Algorithm~\ref{alg:topk} combines learned range access and adaptive expansion as the joint PLR module to evaluate $f_{\mathrm{nn}}(\mathcal O,q,k)$. It takes $G,\mathcal O,q,k$, using the candidate index, coordinate map $z$, and valid factor $\gamma$. Lines~4--6 add candidates to $C$, reevaluate $C$ with ExactTopK (Section~\ref{sec:ranked-search}), and obtain $\tau$ from the computed distances. Fewer than $k$ reachable candidates require expansion while vertices remain unseen. With $k$ results and $\gamma>0$, increasing $\rho$ beyond $\tau/\gamma$ can skip small rounds. A limit on expansion rounds bounds repeated probes when the lower bound is weak; exact search over all vertices in $\mathcal O$ then completes the \mbox{query (line~10)}.

\begin{algorithm}[tb]
  \caption{Graph-distance $k$NN with coordinate-guided access}
  \label{alg:topk}
  \small
  \begin{algorithmic}[1]
    \Require $G$, nonempty $\mathcal O$, $q,k$; candidate index, $z$, valid $\gamma$
    \State $C\gets\varnothing$; estimate initial $\rho>0$ from $k,|\mathcal O|,z$
    \While{the expansion-round limit is not reached}
      \State $Q\gets$ square centered at $z(q)$ with half-width $\rho$
      \State $C\gets C\cup\Call{AccessCandidates}{\mathcal O,Q}$
      \State Retain the result of $\Call{ExactTopK}{G,q,C,k}$
      \State $\tau\gets$ the $k$th retained distance, or $+\infty$ if fewer than $k$
      \State \textbf{if} $C=\mathcal O$ or $\gamma\rho>\tau$ \textbf{then} \Return the retained vertex sequence
      \State Increase $\rho$ geometrically, using finite $\tau/\gamma$ if $\gamma>0$
    \EndWhile
    \State \Return the vertex sequence from $\Call{ExactTopK}{G,q,\mathcal O,k}$
  \end{algorithmic}
\end{algorithm}

When vertices in $\mathcal O$ are dense, GLI can instead read whole Morton-prefix partitions in lower-bound order without expanding $Q$. The minimum scaled Euclidean distance from $z(q)$ to any unread partition's enclosing box or skipped vertex supplies $\eta$ for the same stopping test (Equation~\ref{eq:safe-stop}).

\subsection{Graph and Index Updates}
\label{sec:maintenance}

Algorithm~\ref{alg:update} applies a structural update, property assignment, or nonnegative edge-weight assignment $\Delta G$ to the current graph $G$, stored weights $w$, and index in place. Current records, adjacency insertion buffers, and the views' $H,D$ expose completed updates immediately; rewriting base arrays $A$ and refitting models $M$ wait until a view merge. For graph-distance $k$NN, affected distance bounds are repaired before the next~query.

\begin{algorithm}[tb]
  \caption{ApplyChange$(G,\Delta G)$}
  \label{alg:update}
  \small
  \begin{algorithmic}[1]
    \Require Current graph $G$, stored weights $w$, index, update $\Delta G$
    \State Identify affected views and old entries; create missing local views
    \State Apply $\Delta G$ to records and adjacency base arrays/buffers
    \For{each affected view $W=(A,M,H,D)$ and identifier $i_x$}
      \State Remove the previous $i_x$ entry from $D$
      \State $c'\gets$ current sort key, or $\bot$ if the entry is removed
      \State $H[i_x]\gets c'$
      \State \textbf{if} $c'\neq\bot$ \textbf{then} insert $(c',i_x)$ into $D$
      \If{$|H|$ reaches the view's merge threshold}
        \State $(A,M)\gets\Call{MergeAndFit}{W}$
        \State $H\gets\varnothing$; $D\gets\varnothing$
      \EndIf
    \EndFor
    \State Update affected candidate partitions and distance bounds
    \State Invalidate outdated topology-dependent state
  \end{algorithmic}
\end{algorithm}

\begin{figure}[tb]
  \centering
  \includegraphics[width=.80\linewidth]{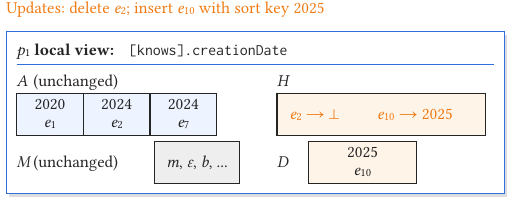}
  \caption{Updates to $p_1$'s local view. Deleting $e_2$ and inserting $e_{10}$ change $H,D$ while retaining $A,M$.}
  \Description{One enclosing box contains p1's local [knows].creationDate view after deleting e2 and inserting e10 with creationDate 2025. The base A retains entries (2020,e1), (2024,e2), and (2024,e7), and M retains its position model. H maps e2 to the deletion marker and e10 to sort key 2025; D holds the live entry (2025,e10). Orange highlights H and D, where the updates are stored.}
  \label{fig:update-example}
\end{figure}

\textbf{Update visibility.} Lines~1--2 identify affected global/local views, then update graph records, adjacency base arrays, and insertion buffers. If local indexing is configured and an endpoint has no view, its first matching edge creates an empty local view. An edge insertion appends its identifier to the source vertex's outgoing buffer and the target vertex's incoming buffer; a deletion marks the edge record inactive. Each affected view replaces the identifier's pending value in hash map $H$ and its live entry in ordered set $D$ (lines~3--7). Removing an element or its indexed property stores $\bot$ only in $H$, suppressing its entry in this view. The current entry set $U$ is therefore
\begin{equation}
  U=\{(c,i_x)\in A\mid i_x\notin\operatorname{dom}(H)\}\cup D.
  \label{eq:visible-entries}
\end{equation}
Here $A$ contributes its array entries to the set union. Algorithm~\ref{alg:property-access} scans $A$ and $D$, using $H$ to skip outdated entries, without copying $U$ into a separate structure. An edge-property change updates that field's \emph{global view} and any configured \emph{local views} at the edge's endpoints. Figure~\ref{fig:update-example} deletes $e_2$ and inserts $e_{10}=(i_{e_{10}},p_1,p_6)$ with label \texttt{knows} and \texttt{creationDate}=2025. In $p_1$'s view, $H$ suppresses $e_2$'s old entry and $D$ adds $(2025,i_{e_{10}})$; base array $A$ and position models $M$ stay unchanged. The outgoing range $[2023,2025]$ now returns $e_7,e_{10}$.

\textbf{Batched merging.} A view merge limits the extra scans caused by pending and outdated entries. When the number $|H|$ of changed identifiers reaches the merge threshold, MergeAndFit writes the current entries $U$ into a new base array $A$ (line~9), processing old segments in sort-key order. Insertions go to their corresponding ranges; changed segments are refitted and split if needed. For an unchanged segment, let $\Delta b$ be the net change in the number of preceding entries; primes denote its metadata after the merge. GLI reuses the fitted model as follows:
\begin{equation}
  b'=b+\Delta b,\qquad
  \widehat r'(c)=\widehat r(c),\qquad
  \varepsilon'=\varepsilon.
  \label{eq:segment-reuse}
\end{equation}
Its unchanged sort keys and local positions preserve the same residuals. One insertion before a segment, for example, shifts its offset from 6 to 7 without changing a local prediction of $2.5$. The merge replaces $A$ and $M$ together, then clears $H$ and $D$. Adjacency merging similarly moves buffered edge identifiers into the adjacency base arrays, removing identifiers of deleted edges.

Inserting directly into a packed sorted array may shift $\Theta(|A|)$ entries. For a view $W=(A,M,H,D)$, GLI instead records a pending change in expected $O(\log(1+|H|))$ time between merges: $H$ supports expected constant-time access, while $D$ has at most $|H|$ entries. A merge costs expected $O(|A|+|H|)$, spreading the rewriting of $A$ across a batch. A graph update incurs this cost for each affected view, plus its record, adjacency, and distance-bound maintenance; deleting a vertex also processes its incident edges.

\textbf{Graph-distance $k$NN maintenance.} Lines~13--14 keep candidate access and distance bounds valid after graph updates. Coordinate changes update affected prefix partitions or the candidate index's insertion/deletion buffers, plus each affected partition's enclosing box. Adding existing vertices to or removing them from query scope $\mathcal O$ uses the same candidate-index updates without changing $G$. Buffered changes remain searchable until rebuilding. Coordinates outside the encoded grid range require re-encoding the candidate index.

GLI checks distance bounds against changes to the edges and properties they depend on. For Equation~\ref{eq:edge-bound}, this covers new or reweighted edges and edges incident to vertices whose coordinates changed. Each affected edge $e=(i_e,u,v)$ with $\|z(u)-z(v)\|_2>0$ updates the factor as
\begin{equation}
  \gamma'=\min\!\left\{\gamma,
       \frac{w(e)}{\|z(u)-z(v)\|_2}\right\}.
  \label{eq:scale-update}
\end{equation}
Edge deletions and weight increases at fixed coordinates $z(v)$ preserve the old factor. GLI invalidates the topology-dependent state used for distance evaluation (Section~\ref{sec:ranked-search}) and runs current-graph Dijkstra search until that state is rebuilt. For example, in Figure~\ref{fig:guided-access}, lowering the weight of the edge from $q$ to $a$ from 40 to 5 changes the answer to $(a,c)$. Sort keys of vertices in $\mathcal O$ stay fixed because their coordinates are unchanged, so GLI updates graph evaluation and its bounds while retaining the position models.

\section{Evaluation}
\label{sec:evaluation}
\suppressfloats[t]
\captionsetup[table]{skip=4pt}

We evaluate how GLI accelerates graph search and maintains this benefit under updates, measuring construction, graph-element access, composed queries, and maintenance. Ablations measure the roles of learning, pruning, and buffering.

\subsection{Experimental Setup}
\label{sec:exp-setup}

\paragraph{Data and workloads.}
Table~\ref{tab:datasets} lists the graph sizes. DBLP~\cite{yang2012groundtruth}, Twitch~\cite{twitchgamers}, and Wikipedia~\cite{lissandrini2018microbenchmark} test complete outgoing adjacency, vertex insertion, edge insertion, and edge deletion, following the operation categories studied by Aster~\cite{aster}. An LDBC-derived property graph~\cite{ldbc_snb_interactive} tests vertex/edge selection, selection followed by bounded-hop traversal, and incident-edge range selection. USA tests large-scale equality search on vertex longitude and edge distance, imported as textual property values from coordinates and edge weights. USA and eleven regional DIMACS graphs~\cite{dimacs9} also test graph-distance $k$NN, combining learned candidate access with exact graph-distance evaluation. The fraction of vertices in the $k$NN query scope is $\mu=|\mathcal O|/|V|$; Table~\ref{tab:query-parameters} gives the $k$NN settings.

LDBC property-maintenance batches modify vertex names/dates and edge creation dates, with operation counts of approximately $1\%$, $5\%$, or $10\%$ of the workload's 14,293 \texttt{Person} vertices and \texttt{knows} edges (Figure~\ref{fig:exp-property-maintenance}(a)). USA uses 200 edge-property changes. Maintenance cost per effective change includes a final drain that completes pending merges or rebuilding. Queries run before updates (initial), between updates and the drain (visible), and after the drain~(drained).

\begin{table}[tb]
  \caption{Graph sizes. Road edge counts include both directions; USA property tests store one edge per reciprocal pair.}
  \label{tab:datasets}
  \centering
  \small
  \renewcommand{\arraystretch}{.9}
  \setlength{\tabcolsep}{4pt}
  \begin{tabular}{@{}lrrr@{}}
    \toprule
    Dataset & $|V|$ & $|E|$ & $|E|/|V|$ \\
    \midrule
    DBLP & 425,957 & 1,049,866 & 2.46 \\
    Twitch & 168,114 & 6,797,557 & 40.43 \\
    Wikipedia & 3,333,397 & 123,709,902 & 37.11 \\
    \midrule
    LDBC-derived & 184,329 & 767,894 & 4.17 \\
    USA & 23,947,347 & 58,333,344 & 2.44 \\
    \midrule
    NY & 264,346 & 733,846 & 2.78 \\
    BAY & 321,270 & 800,172 & 2.49 \\
    COL & 435,666 & 1,057,066 & 2.43 \\
    FLA & 1,070,376 & 2,712,798 & 2.53 \\
    NW & 1,207,945 & 2,840,208 & 2.35 \\
    NE & 1,524,453 & 3,897,636 & 2.56 \\
    CAL & 1,890,815 & 4,657,742 & 2.46 \\
    LKS & 2,758,119 & 6,885,658 & 2.50 \\
    E & 3,598,623 & 8,778,114 & 2.44 \\
    W & 6,262,104 & 15,248,146 & 2.43 \\
    CTR & 14,081,816 & 34,292,496 & 2.44 \\
    \bottomrule
  \end{tabular}
\end{table}

\begin{table}[tb]
  \caption{Graph-distance $k$NN settings; defaults are bold.}
  \label{tab:query-parameters}
  \centering
  \small
  \setlength{\tabcolsep}{4pt}
  \begin{tabular}{@{}cl@{}}
    \toprule
    Parameter & Values \\
    \midrule
    $k$ & $10,\mathbf{20},30,40,60,80,100$ \\
    $\mu$ & $0.0001,0.0005,0.001,0.005,\mathbf{0.01},0.05,0.1,0.5$ \\
    \bottomrule
  \end{tabular}
\end{table}

\paragraph{Baselines.}
Graph-operation comparisons include AsterDB~\cite{aster}, Neo4j~\cite{neo4j}, ArangoDB~\cite{arangodb}, JanusGraph~\cite{janusgraph}, NebulaGraph~\cite{nebulagraph}, OrientDB~\cite{orientdb}, and PostgreSQL~\cite{postgresql}. Property-query and maintenance tests compare GLI, AsterDB, and Neo4j. In these tests, AsterDB stores stable edge identifiers and typed properties through an adapter to its column families; global property selection scans the stored records. Neo4j 3.5.35 uses native vertex-property indexes and relationship scans. For graph-distance $k$NN, KNN-Index~\cite{knnindex} stores per-vertex nearest-neighbor lists, whereas TEN-Index~\cite{progressivetopk} uses hierarchical exact search. Their query-specific structures provide a comparison with GLI's graph storage and candidate index.

\paragraph{Measurements.}
Experiments run on an AWS EC2 r8i.4xlarge instance with 16 Intel Xeon 6 vCPUs (up to 3.9 GHz) and 128 GiB of memory.\footnote{\url{https://aws.amazon.com/ec2/instance-types/r8i/}} Graph/property requests use one sequential client and report mean request latency; GLI's native query path is single-threaded. We report construction time, process peak resident set size (RSS) during loading and construction, query latency, and update cost. Basic/property construction measures loading through query readiness; graph-distance $k$NN construction excludes graph loading and cached preprocessing. Update-call latency and maintenance including final drain are reported separately, retaining each backend's durability semantics. Dashed lines mark the transition from linear to logarithmic scaling, with \mbox{the same scale for all methods}.

\subsection{Construction and Space}
\label{sec:exp-construction}

\begin{figure}[tb]
  \centering
  \includegraphics[width=.76\columnwidth]{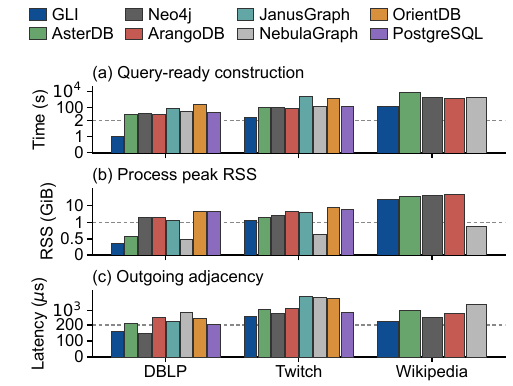}
  \caption{Basic-graph build, process peak RSS, and complete outgoing adjacency.}
  \Description{Three aligned grouped bar charts compare query-ready construction, process peak RSS, and complete outgoing adjacency latency on DBLP, Twitch, and Wikipedia. Eight methods have results on DBLP and Twitch; five have results on Wikipedia. GLI builds fastest, while memory and adjacency advantages depend on the dataset and peer.}
  \label{fig:exp-graph-core}
\end{figure}

GLI reaches query readiness $11.3$--$14.8{\times}$ faster than the fastest measured peer on each basic graph (Figure~\ref{fig:exp-graph-core}(a)). It takes $1.02$, $5.03$, and $115.62$ seconds on DBLP, Twitch, and Wikipedia. Direct loading builds graph records and adjacency base arrays. Property graphs additionally require sorted index entries and position-model fitting, yet GLI builds LDBC $12.9{\times}$ faster than AsterDB and $11.1{\times}$ faster than Neo4j (Table~\ref{tab:property-costs}). Five methods complete on Wikipedia; the others cannot complete initialization within the available resources.

\begin{table}[tb]
  \caption{Property-graph construction and process peak RSS.}
  \label{tab:property-costs}
  \centering
  \small
  \setlength{\tabcolsep}{5pt}
  \begin{tabular}{@{}llrrr@{}}
    \toprule
    Graph & Metric & GLI & AsterDB & Neo4j \\
    \midrule
    LDBC & Build (s) & \textbf{1.95} & 25.16 & 21.64 \\
         & RSS (GiB) & 0.62 & \textbf{0.49} & 1.95 \\
    USA & Build (s) & \textbf{77.43} & 828.00 & 729.37 \\
        & RSS (GiB) & 23.54 & \textbf{11.78} & 18.89 \\
    \bottomrule
  \end{tabular}
\end{table}

GLI uses $1.38$--$1.56{\times}$ less process peak RSS than AsterDB and $1.58$--$5.42{\times}$ less than Neo4j across all three basic graphs (Figure~\ref{fig:exp-graph-core}(b)). Its compact adjacency and entry arrays avoid large per-element structures, although RSS also includes runtime overhead. NebulaGraph has lower RSS on Twitch and Wikipedia. On LDBC, GLI uses about one-third of Neo4j's RSS but $27\%$ more than AsterDB; USA also has a larger GLI footprint. Global and local views use this extra space to speed selective access.

\begin{figure}[tb]
  \centering
  \includegraphics[width=.86\columnwidth]{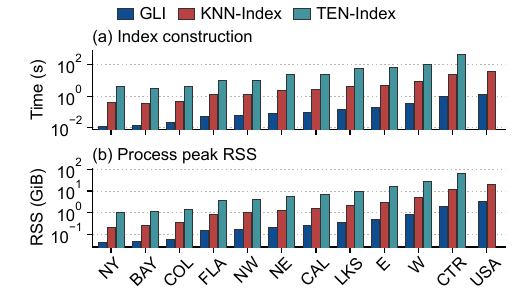}
  \caption{Graph-distance $k$NN index construction and process peak RSS, $k=20$, $\mu=0.01$.}
  \Description{Two log-scale grouped bar charts compare the timed index-construction component and process peak RSS on twelve road networks. GLI has lower values than KNN-Index and the available TEN-Index results. These construction components do not include all query/update initialization. Missing TEN bars are unavailable measurements.}
  \label{fig:exp-ranked-costs}
\end{figure}

GLI's graph-distance $k$NN index construction is fast across twelve graph sizes (Figure~\ref{fig:exp-ranked-costs}). On E and W, its index construction is $286$--$338{\times}$ faster than TEN-Index and $26.2$--$26.7{\times}$ faster than KNN-Index, using $31.0$--$34.2{\times}$ and about $6{\times}$ less RSS, respectively. The advantage extends to USA: GLI builds its candidate index in $1.40$ seconds with $3.29$ GiB process peak RSS, $27.4{\times}$ faster with $6.06{\times}$ lower RSS than KNN-Index. Compact position models avoid constructing per-vertex nearest-neighbor lists. TEN-Index cannot complete USA construction within the resource limits.

\subsection{Graph-Element Access}
\label{sec:exp-access}

\paragraph{Complete outgoing adjacency.}
GLI retrieves complete outgoing neighbor lists $1.45$--$3.24{\times}$ faster than AsterDB across all three basic graphs (Figure~\ref{fig:exp-graph-core}(c)). It reads adjacency base arrays and insertion buffers, checking current edge records without searching property indexes. This direct path is $6.7\%$ slower than Neo4j on DBLP but $1.54{\times}$ and $1.58{\times}$ faster on Twitch and Wikipedia. Learned property access thus preserves \mbox{efficient adjacency reads}.

\begin{figure}[tb]
  \centering
  \includegraphics[width=.82\columnwidth]{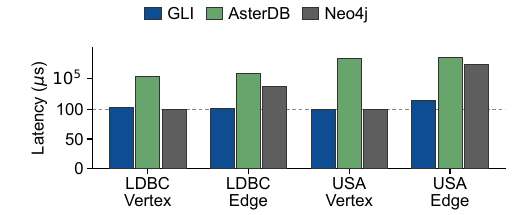}
  \caption{Vertex and edge equality; exact-count output.}
  \Description{Four bar groups compare GLI, AsterDB, and Neo4j on LDBC vertex equality, LDBC edge equality, USA vertex equality, and USA edge equality. GLI's strongest gains are in edge selection. Neo4j is faster on LDBC vertex selection. All methods use the same scale within the chart.}
  \label{fig:exp-equality}
\end{figure}

\paragraph{Property selection.}
GLI accelerates vertex and edge equality selection relative to AsterDB (Figure~\ref{fig:exp-equality}). LDBC queries select vertices by \texttt{firstName} and edges by \texttt{creationDate}. Lookup by sort key before current-value checks avoids a global record scan, giving $1059{\times}$ lower latency on vertices and $1877{\times}$ on edges than AsterDB. Against Neo4j, the strongest gain is edge selection: $107.4{\times}$ on LDBC and $2888{\times}$ on USA. GLI is $1.54{\times}$ slower for indexed LDBC vertex equality and close on USA.

\begin{figure}[tb]
  \centering
  \includegraphics[width=.86\columnwidth]{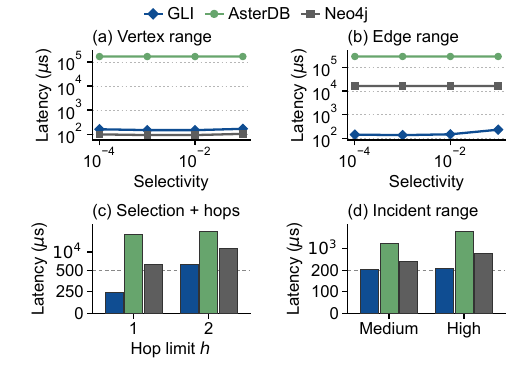}
  \caption{LDBC range and composed queries: (c) selection followed by bounded-hop traversal; (d) incident-edge range selection on medium/high-degree vertices.}
  \Description{The upper panels vary vertex- and edge-range selectivity from 0.01 to 10 percent. The lower panels compare selection followed by one- and two-hop traversal, and incident-edge range selection. GLI has lower latency than both peers for the edge and composed queries; Neo4j has lower vertex-range latency.}
  \label{fig:exp-composition}
\end{figure}

GLI retains selective access as ranges widen (Figure~\ref{fig:exp-composition}(a--b)). Using vertex \texttt{birthday} and edge \texttt{creationDate} ranges, we vary the matching fraction of queried field elements (selectivity) from $0.01\%$ to $10\%$. GLI improves on AsterDB by $1017$--$1154{\times}$ for vertices and $1221$--$2075{\times}$ for edges. Compared with Neo4j, edge ranges are $70.0$--$118.6{\times}$ faster, whereas vertex ranges are $1.60$--$1.63{\times}$ slower. Models locate boundaries; scanning matches and checking current values account for the remaining work, avoiding a global scan where peers lack a selective edge-property path.

\subsection{Composed and Ranked Queries}
\label{sec:exp-composed}

\paragraph{Selection with graph relations.}
GLI uses property access to reduce work inside composed queries (Figure~\ref{fig:exp-composition}(c--d)). It locates starting vertices before bounded-hop traversal, giving $5.73{\times}$ and $15.50{\times}$ lower one- and two-hop latency than Neo4j, and $731{\times}$ and $257{\times}$ lower latency than AsterDB. For incident-edge range selection, we select $1\%$ of each sampled vertex's \texttt{knows} edges. Medium/high-degree groups are the middle/upper thirds of nonempty neighborhoods ordered by degree. GLI's local views restrict selection to the requested neighborhood, improving latency by $7.12$--$15.23{\times}$ against AsterDB and $1.89$--$2.98{\times}$ against Neo4j. Global and local views limit the entries to scan; their models accelerate boundary lookup.

\begin{figure}[tb]
  \centering
  \includegraphics[width=.82\columnwidth]{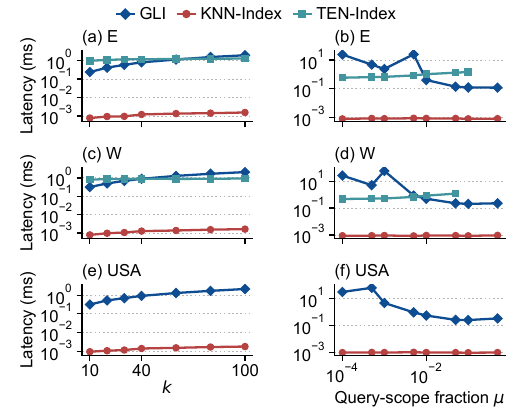}
  \caption{Graph-distance $k$NN: varying $k$ (left, $\mu=0.01$) and query-scope fraction $\mu$ (right, $k=20$).}
  \Description{Six line panels report exact road-network nearest-neighbor query latency. Three rows correspond to E, W, and USA; the left column varies k and the right column varies the fraction of vertices in the query scope O. KNN-Index is consistently fastest. GLI is competitive with TEN-Index at smaller result counts and higher fractions on E and W, but becomes slower for sparser vertices in O or larger result sets. Missing TEN points are not interpolated.}
  \label{fig:exp-ranked-queries}
\end{figure}

\paragraph{Graph-distance $k$NN.}
At $k=20$, $\mu=0.01$, GLI answers E and W in $0.417$ and $0.498$ ms (Figure~\ref{fig:exp-ranked-queries}), using $31.0$--$34.2{\times}$ less RSS than TEN-Index. Its queries remain faster than TEN-Index through $k=60$ on E and $k=40$ on W. Larger result sets require more exact distance evaluations and favor TEN-Index's hierarchy. KNN-Index's stored answers give still lower latency, but GLI uses about $6{\times}$ less RSS and builds over $26{\times}$ faster on these graphs.

GLI answers the density sweep in $0.12$--$0.53$ ms when $\mu\geq0.01$; sparser vertices in $\mathcal O$ require wider candidate searches and favor TEN-Index. This is the tradeoff for GLI's small candidate index: faster index construction, but more query-time distance evaluation over larger candidate ranges. GLI completes all plotted settings; TEN-Index exceeds the USA resource limit and the two-hour initialization limit on E at $\mu=0.5$ and W at $\mu=0.1$.

\subsection{Dynamic Maintenance}
\label{sec:exp-maintenance}

\begin{figure}[tb]
  \centering
  \includegraphics[width=.76\columnwidth]{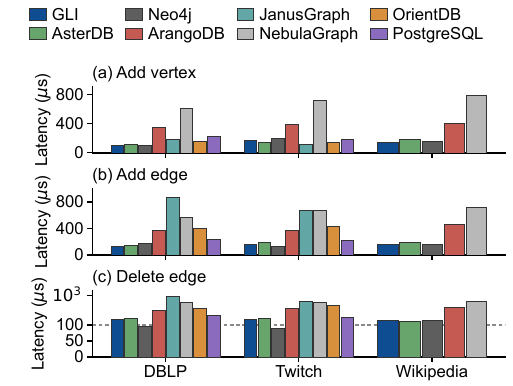}
  \caption{Structural-update latency, before final drain.}
  \Description{Three aligned bar charts compare adding a vertex, adding an edge, and deleting an edge on DBLP, Twitch, and Wikipedia. The operations are measured separately. GLI is competitive with AsterDB and Neo4j, with some edge-update deficits against Neo4j.}
  \label{fig:exp-structure-updates}
\end{figure}

\paragraph{Structural changes.}
GLI has lower call latency than AsterDB in seven of nine structural-update cases (Figure~\ref{fig:exp-structure-updates}). Edge insertions append identifiers to adjacency insertion buffers; deletions mark records inactive. GLI's edge deletion is slower than Neo4j's on DBLP/Twitch and $11.7\%$ slower than AsterDB's on Wikipedia. Including final drain, GLI is $1.10$--$1.17{\times}$ faster than AsterDB across all three graphs and within $9\%$ of Neo4j (Table~\ref{tab:inclusive-maintenance}).

\begin{table}[tb]
  \caption{Structural maintenance including final drain ($\mu$s per effective update).}
  \label{tab:inclusive-maintenance}
  \centering
  \small
  \setlength{\tabcolsep}{6pt}
  \begin{tabular}{@{}lrrr@{}}
    \toprule
    Dataset & GLI & AsterDB & Neo4j \\
    \midrule
    DBLP & \textbf{130.13} & 152.56 & 139.36 \\
    Twitch & 169.43 & 186.34 & \textbf{156.24} \\
    Wikipedia & \textbf{152.38} & 177.84 & 166.47 \\
    \bottomrule
  \end{tabular}
\end{table}

\paragraph{Property changes and subsequent queries.}
Across the property-maintenance workloads, GLI costs $139$--$1934~\mu$s per effective change including final drain, up to $2.23{\times}$ faster than AsterDB. A large base array raises the merge cost per change when the update batch is small, even when models are reused.

\begin{figure}[tb]
  \centering
  \includegraphics[width=.78\columnwidth]{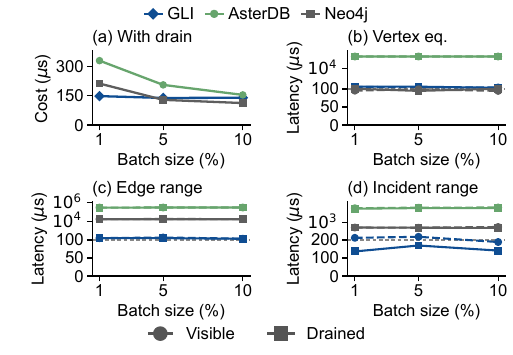}
  \caption{LDBC maintenance and post-update queries; panel (d) measures incident-edge range selection.}
  \Description{Panel a reports inclusive update cost for batches whose operation counts are approximately 1, 5, and 10 percent of the combined Person-plus-knows element count. The other panels report vertex equality, edge range at 0.1 percent selectivity, and high-degree incident-edge range selection. Dashed and solid curves distinguish visible and drained queries. GLI retains its edge and local-query advantages, while Neo4j retains its vertex-query advantage.}
  \label{fig:exp-property-maintenance}
\end{figure}

GLI preserves fast selective reads as properties change (Figure~\ref{fig:exp-property-maintenance}(b--d)). Across the visible and drained phases, GLI is $1619$--$2235{\times}$ faster than AsterDB on edge-range queries and $14.4$--$26.3{\times}$ faster on incident-edge range selection. View merging removes pending-entry work and further reduces local-query latency.

\begin{figure}[tb]
  \centering
  \includegraphics[width=.89\columnwidth]{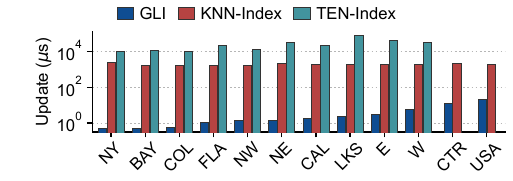}
  \caption{$k$NN query-scope update latency. GLI and KNN-Index add or remove vertices; TEN-Index moves membership between vertices. TEN-Index could not initialize these update tests on CTR~and~USA.}
  \Description{Grouped log-scale bars show latency for changing membership in the kNN query scope O on twelve graphs before final drain. GLI and KNN-Index measure adding vertices to and removing vertices from O, while TEN-Index moves membership from one vertex to another. TEN-Index could not initialize the update tests on CTR and USA. This initialization includes more than the timed construction component in Figure 8. GLI's bars are lower; drain-inclusive costs per effective change are reported separately for Full GLI and minus buffer.}
  \label{fig:exp-ranked-updates}
\end{figure}

\paragraph{Changes affecting graph-distance $k$NN.}
GLI adds vertices to or removes them from the $k$NN query scope $\mathcal O$ without rewriting per-vertex nearest-neighbor answers. Figure~\ref{fig:exp-ranked-updates} reports latency of $0.5$--$20.5~\mu$s across twelve graphs, $348$--$624{\times}$ lower than KNN-Index on E/W and $99.8{\times}$ lower on USA.

Changes to topology or weights also affect graph-distance evaluation. On USA, batches of 20 updates are followed by 100 queries at $k=20$, $\mu=0.01$. In this controlled trace, maintenance costs $75.71$ ms per topology change and $0.520~\mu$s per weight change. After these updates, query latency is $10.07$ ms for topology changes and $10.09$ ms for weight changes.

\subsection{Ablation and Sensitivity}
\label{sec:exp-ablation}

We isolate learned access, candidate pruning, and buffered maintenance, then test parameter sensitivity. Each ablation changes one component of Full GLI. \texttt{-PLR} removes joint position mapping and adaptive expansion of $Q$, using fixed expansion of $Q$ with the same exact-distance routine; \texttt{-Buf} rebuilds the candidate index after each update instead of buffering changes. \texttt{-Part} removes Morton-prefix partitions, and \texttt{-W-pref} disables the weight-scaled stopping bound. Parameter tests vary prefix length, candidate multiplier, and model-segment controls with a fixed query workload per test.

\begin{figure}[tb]
  \centering
  \includegraphics[width=\columnwidth]{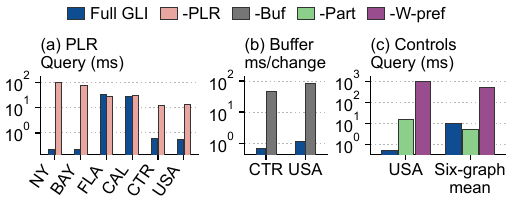}
  \caption{Ablation: (a) joint PLR; (b) update cost including final drain; (c) partitioning and stopping controls.}
  \Description{Three side-by-side panels compare Full GLI with minus PLR on six road graphs, minus buffer on CTR and USA, and minus Part and minus W-pref on USA and the six-graph mean. Panels a and c measure query latency in milliseconds; panel b measures milliseconds per effective change including final drain. Joint PLR reduces query latency strongly on four graphs, changes little on CAL and is slower on FLA. Buffering reduces maintenance cost on both graphs. Partitioning helps USA but increases the six-graph mean; the stopping bound helps both workloads.}
  \label{fig:exp-learning-buffer}
\end{figure}

\paragraph{PLR and buffering.}
Joint PLR reduces query latency by $446.3{\times}$ and $328.6{\times}$ on NY and BAY, and $21.0{\times}$ and $24.9{\times}$ on CTR and USA (Figure~\ref{fig:exp-learning-buffer}(a)). Position prediction narrows each index probe; adaptive expansion chooses how much candidate and graph work follows. Their combination gives large gains when fixed expansion repeatedly searches ranges yielding few new candidates. CAL changes little and fixed expansion is $1.22{\times}$ faster on FLA, so the benefit depends on candidate distribution. Latency for changing membership in the $k$NN query scope $\mathcal O$ differs by at most $0.1~\mu$s; the module mainly improves query processing.

Buffering reduces maintenance cost by $70.0{\times}$ on CTR and $72.7{\times}$ on USA, including final drain after 200 changes (Figure~\ref{fig:exp-learning-buffer}(b)). Query latency differs by less than $2\%$ across the initial, visible, and drained phases. Buffering amortizes base rewriting and refitting while preserving selective reads.

An LDBC same-core control replaces learned lookup in global and local views with ordered maps, retaining graph storage and query semantics. Full GLI is faster on 20 of 35 settings without updates (up to $1.51{\times}$) and 24 of 36 after merging. Prediction reduces boundary-location work, but scanning matches and reading pending changes can dominate it. Edge-query gains over scan-based peers (Section~\ref{sec:exp-access}) also reflect fewer record reads.

\paragraph{Partitioning and stopping.}
Prefix partitions reduce USA query latency by $31.3{\times}$, while the weight-scaled stopping bound reduces it by $1902.6{\times}$ (Figure~\ref{fig:exp-learning-buffer}(c)). Partitions skip disjoint entry groups before model probes; the bound avoids exact evaluation of vertices that cannot improve the answer. Across the six graphs in Figure~\ref{fig:exp-learning-buffer}(a), the bound gives a $52.9{\times}$ improvement. Partitioning instead increases the mean by $1.95{\times}$: processing partitions can cost more than it saves on smaller candidate sets.

\begin{figure}[tb]
  \centering
  \includegraphics[width=.76\columnwidth]{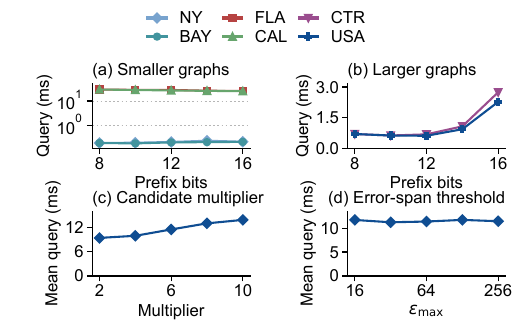}
  \caption{Parameter sensitivity. Top: query-only prefix sweep. Bottom: mean post-update latency over six~graphs.}
  \Description{Four panels vary partition-prefix length, candidate multiplier and error-span threshold. Prefix lengths above twelve bits increase CTR and USA query cost. The six-graph mean increases as the candidate multiplier grows from two to ten, while changing the error-span threshold from sixteen to 256 has a smaller effect.}
  \label{fig:exp-prefix}
\end{figure}

\paragraph{Parameter choices.}
Prefix length controls the number and spatial extent of the Morton-prefix partitions in Section~\ref{sec:guided-access}. We vary it over $8,10,12,14,16$ bits with $k=20$ and $\mu=0.01$ (Figure~\ref{fig:exp-prefix}(a--b)). Finer partitions tighten candidate bounds but leave more partitions to process. On USA, $10$--$12$ bits give about $0.62$ ms, versus $2.28$ ms at 16 bits; CTR follows the same trend. A moderate prefix length, such as the 12-bit default, balances these costs.

The candidate multiplier sets the target number of accessed vertices relative to $k$ for the initial expansion range. In a separate update-then-query sweep on the same six graphs, values $2,4,6,8,10$ give mean query latencies of $9.44$--$13.91$ ms (Figure~\ref{fig:exp-prefix}(c)). A larger initial range avoids some expansion rounds but admits more exact-distance work; $2$--$4$ is preferable here. The error-span threshold $\varepsilon_{\max}$ controls splitting of candidate-index model segments (Section~\ref{sec:guided-access}). Values $16,32,64,128,256$ change the mean by less than $5\%$ (panel~(d)), as does varying $L_{\min}$ from $32$ to $512$. Defaults are $\varepsilon_{\max}=64$, $L_{\min}=128$, and $L_{\max}=4096$. These controls tune local probing; prefix length and the candidate multiplier have a larger effect on total query work.

\section{Related Work}
\label{sec:related-work}

\subsection{Dynamic Graph Storage}

Dynamic graph stores balance adjacency locality with updates. Array-based designs use snapshots in LLAMA~\cite{llama} and gaps in Teseo~\cite{teseo}. Compact alternatives use degree-adaptive containers in Sortledton~\cite{sortledton} and identifier-prefix grouping in Spruce~\cite{spruce}. To absorb updates, LiveGraph~\cite{livegraph} uses transactional edge logs, LSMGraph~\cite{lsmgraph} maintains adjacency across LSM-style levels, and Aster~\cite{aster} mixes edge- and vertex-grained records. For concurrent or distributed access, RapidStore~\cite{rapidstore} separates version management from graph data, while ByteGraph~\cite{bytegraph} stores edge trees.

GLI addresses value-based selection alongside adjacency lookup. Learned global and vertex-local views narrow the search, while identifiers connect matches to current records for graph operations.

\subsection{Learned Indexes}

The Recursive Model Index~\cite{learnedindex} predicts positions from key distributions. FITing-Tree~\cite{fittingtree} uses error-bounded linear segments, the PGM-index~\cite{pgmindex} recursive approximations, and RadixSpline~\cite{radixspline} radix-guided splines. For updates, ALEX~\cite{alex} uses gapped arrays; LIPP~\cite{lipp} expands trees; DILI~\cite{dili} adapts layouts to the data distribution. Benchmarks study in-memory learned lookup~\cite{benchmarkinglearnedindexes} and on-disk layout and scan costs~\cite{updatablelearnedbench}.

Multidimensional indexes~\cite{gaede1998} combine attributes. Flood~\cite{flood} learns partitions from data and queries; Tsunami~\cite{tsunami} adapts them to correlations and skew. ML-index~\cite{mlindex} maps partitions into one dimension; TBSI~\cite{tbsi} combines spatial partitioning with Transformer models. Under updates, SLBRIN~\cite{slbrin} separates historical and recent ranges, STUBRIN~\cite{stubrin} predicts distribution changes, SUPLI~\cite{supli} buffers changes within uniform partitions, and FlexFlood~\cite{flexflood} partially reconstructs skewed partitions. Learned filters support approximate membership in Fast Partitioned Learned Bloom Filter~\cite{fastplbf} and data-series pruning in LeaFi~\cite{leafi}.

GLI extends position prediction to graph-defined scopes. Edge insertions change which edges local views index even when existing values stay unchanged; searchable buffers and selective refitting maintain the corresponding entries and models.

\subsection{Indexes for Graph Queries}

Cypher~\cite{cypher} and G-CORE~\cite{gcore} express property selection and navigation. For execution, A+ indexes~\cite{aplusindexes} sort property-based one- and two-hop adjacency views; columnar graph processing~\cite{columnargraphdb} uses list-based execution; K\`uzu~\cite{kuzu} factorizes intermediate results; Graphflow~\cite{subgraphjoins} combines binary and worst-case-optimal joins. Where A+ indexes partition and sort adjacency, GLI learns positions within global and vertex-local views to narrow boundary search before traversal and ranking.

Weighted-path indexes reduce distance work through candidate restriction or stored path information. Incremental Euclidean restriction~\cite{papadias2003spatialnetwork} orders vertices geometrically, and GLAD~\cite{glad} uses grid candidates before exact distance evaluation. ROAD~\cite{roadframework} skips empty regions; G-tree~\cite{gtree} stores hierarchical boundary distances; V-tree~\cite{vtree} retains nearest vertices at region borders. TOAIN~\cite{toain} tunes the query--update tradeoff. H2H~\cite{h2h} accelerates distances with hierarchical labels; TEN-Index~\cite{progressivetopk} supports progressive search through tree decomposition; KNN-Index~\cite{knnindex} stores per-vertex nearest-neighbor lists. GLI combines learned position prediction with adaptive candidate expansion and exact distance evaluation. It avoids maintaining per-vertex answers, trading query latency for faster construction and query-scope updates than KNN-Index.

\section{Conclusion}
\label{sec:conclusion}

We presented GLI, a Graph Learned Index for dynamic graph search. Its global and vertex-local views organize property entries by sort key, with position models accelerating boundary lookup. Element identifiers link selected entries to current records for traversal, incident-edge filtering, and graph-distance $k$NN.

GLI keeps updates searchable in buffers and refits only affected model segments during merging. Experiments show gains in selective edge access and composed queries, alongside fast graph-distance $k$NN index construction and query-scope updates. Same-core controls show where prediction improves ordered lookup; the joint PLR ablation shows how learned probing and adaptive expansion reduce candidate-access work.

GLI currently supports equality/range selection, bounded-hop composition, and top-$k$ ranking, including graph-distance search. Future work will extend value encodings to text prefix and containment predicates, and develop index support for multi-edge pattern matching and property-constrained paths. For these richer queries, updates must also maintain matches involving several edges and conditions on entire paths.

\bibliographystyle{ACM-Reference-Format}
\bibliography{references}

\clearpage
\appendix
\section*{Appendices}
\numberwithin{equation}{section}
\predisplaypenalty=10000
\suppressfloats[t]

\section{Correctness of Property Access and Query Composition}
\label{app:property}

In this appendix, we prove that property selection in Section~\ref{sec:learned-access} returns exactly the matches defined in Section~\ref{sec:queries-changes}. We first relate current graph elements to index entries, then prove boundary location and query composition. The graph is finite, and each query observes a completed update state. Appendix~\ref{app:maintenance} proves that maintenance preserves the state required here.

\subsection{Current Entries and Query Sort Keys}
\label{app:property-state}

Property selection must find matches even when their latest values are still buffered. We first state which current elements the selected view must represent.

Recall $f_{\mathrm p}(X,a,Y)$ from Equation~\ref{eq:property-selection}: query scope $X$ contains vertices or edges with the same label, $a\in\mathcal K$ is a property key, and $Y\subseteq\mathcal A$ contains requested values of one type. With $P(x,a)$ the current value on element $x$, the required result is
\begin{equation}
f_{\mathrm p}(X,a,Y)=\{x\in X:P(x,a)\in Y\}.
  \label{eq:app-property-target}
\end{equation}

For nonempty $X,Y$, the kind and common label of elements in $X$, property key $a$, and value type of $Y$ identify the indexed field. As in Section~\ref{sec:learned-access}, we select its global view $W=(A,M,H,D)$, or its local view when $X$ contains one vertex's incident edges.

Let $X_W$ contain the current elements with a value in this indexed field: all such elements for a global view, or those incident to the owner vertex for a local view. A missing property or a value of another type contributes no element to $X_W$. The chosen view must cover all possible matches in $X$, so $f_{\mathrm p}(X,a,Y)\subseteq X_W$.

As in Section~\ref{sec:hybrid-storage}, entry $(c,i_x)$ pairs element $x$'s identifier with the numeric sort key $c$ of its current value $P(x,a)$. Table~\ref{tab:app-view-state} recalls the entry storage.

\begin{table}[tb]
  \caption{State of the selected view $W$. The base array and its models change at consolidation; $H,D$ make pending changes searchable.}
  \label{tab:app-view-state}
  \centering
  \small
  \begin{tabular}{@{}ll@{}}
    \toprule
    Symbol & Role and contents \\
    \midrule
    $A$ & Base array: entries sorted by $(c,i_x)$ \\
    $M$ & Position models: one per segment of $A$ \\
    $H$ & Latest-change hash map: \\
     & $i_x\mapsto c$ or $\bot$ (entry removed) \\
    $D$ & Ordered delta set: live pending entries \\
    $U$ & Current entry set: unsuppressed base + delta \\
    \bottomrule
  \end{tabular}
\end{table}

Hash map $H$ records the latest change for each identifier in its domain $\operatorname{dom}(H)$. A value $H[i_x]=\bot$ removes the entry; otherwise, ordered delta set $D$ contains the replacement:
\begin{equation}
D=\{(H[i_x],i_x):i_x\in\operatorname{dom}(H),\ H[i_x]\ne\bot\}.
  \label{eq:app-live-deltas}
\end{equation}

A changed identifier must therefore be read from $D$ rather than from its old position in base array $A$. Suppressing base entries named in $H$ gives the current entry set $U$ from Equation~\ref{eq:visible-entries}:
\begin{equation}
U=\{(c,i_x)\in A:i_x\notin\operatorname{dom}(H)\}\cup D.
  \label{eq:app-visible-entries}
\end{equation}

Here the array $A$ denotes its entries in the set union. Queries read $A$ and $D$ directly; $U$ describes their current contents without a second stored copy.

In Figure~\ref{fig:update-example}, deleting edge $e_2$ sets $H[i_{e_2}]=\bot$; inserting edge $e_{10}$ with creation date 2025 adds $(2025,i_{e_{10}})$ to $D$. The unchanged base and visible result are
\begin{equation}
\begin{aligned}
A&=[(2020,i_{e_1}),\underbrace{(2024,i_{e_2})}_{\text{suppressed by }H},(2024,i_{e_7})],\\
U&=\{(2020,i_{e_1}),(2024,i_{e_7}),\underbrace{(2025,i_{e_{10}})}_{\text{read from }D}\}.
\end{aligned}
  \label{eq:app-current-entry-example}
\end{equation}

For correctness, each current element $x\in X_W$ must have exactly one entry with the sort key $c$ of its current value $P(x,a)$. The selected view $W$ must also contain no entries for elements outside $X_W$. These requirements give
\begin{equation}
\begin{aligned}
\{c':(c',i_x)\in U\}&=\{c\}\qquad(x\in X_W),\\
\{i_x:(c,i_x)\in U\}&=\{i_x:x\in X_W\}.
\end{aligned}
  \label{eq:app-view-invariant}
\end{equation}

We now determine which of these current entries a query must read. For equality $Y=\{y\}$, let $c_y$ be the sort key of requested value $y$ and set $c_{\mathrm{lo}}=c_{\mathrm{hi}}=c_y$. For a numeric/date range $Y=[y_{\mathrm{lo}},y_{\mathrm{hi}}]$, use the sort keys of its endpoints as $c_{\mathrm{lo}},c_{\mathrm{hi}}$.

Equal property values have the same sort key. The numeric/date representation also preserves order. For entry $(c,i_x)\in U$, these facts establish coverage in the two query cases:
\begin{equation}
\begin{aligned}
P(x,a)=y&\ \Longrightarrow\ c=c_y=c_{\mathrm{lo}}=c_{\mathrm{hi}},\\
y_{\mathrm{lo}}\leq P(x,a)\leq y_{\mathrm{hi}}
 &\ \Longrightarrow\ c_{\mathrm{lo}}\leq c\leq c_{\mathrm{hi}}.
\end{aligned}
  \label{eq:app-query-encoding}
\end{equation}

Combining these implications with the current-entry requirement gives the property needed by the query proof: every matching element has an entry inside the searched sort-key interval.
\begin{equation}
x\in f_{\mathrm p}(X,a,Y)
\ \Longrightarrow\ \exists(c,i_x)\in U:\ c_{\mathrm{lo}}\leq c\leq c_{\mathrm{hi}}.
  \label{eq:app-encoding-coverage}
\end{equation}

The reverse implication need not hold: distinct text values can have the same hash, a \emph{hash collision}. Table~\ref{tab:app-hash-collision} shows why the sort-key interval may read a nonmatch. Algorithm~\ref{alg:property-access} retrieves each current record by $i_x$ and checks $x\in X$ and $P(x,a)\in Y$.

\begin{table}[tb]
  \caption{Hypothetical hash collision for $X=\{p_1,p_2\}$ and \texttt{firstName}=\texttt{Ge}. The names from Figure~\ref{fig:property-graph} map to illustrative sort key 7. Interval $[7,7]$ reads both entries; the current-value check returns only $p_1$.}
  \label{tab:app-hash-collision}
  \setlength{\tabcolsep}{3pt}
  \centering
  \small
  \begin{tabular}{@{}lcl@{}}
    \toprule
    Current value & Index entry & Exact value check \\
    \midrule
    $p_1$: \texttt{Ge} & $(7,i_{p_1})$ & \texttt{Ge}$=$\texttt{Ge}: keep \\
    $p_2$: \texttt{Mei} & $(7,i_{p_2})$ & \texttt{Mei}$\ne$\texttt{Ge}: reject \\
    \bottomrule
  \end{tabular}
\end{table}

Having shown that every match has an entry in the query's sort-key interval, we now prove that learned search locates this entire interval in base array $A$, including repeated keys.

\subsection{Exact Boundary Location}
\label{app:boundaries}

Algorithm~\ref{alg:property-access} locates two insertion positions in sorted base array $A$: $r_{\mathrm{lo}}$, the first position whose sort key is at least $c_{\mathrm{lo}}$, and $r_{\mathrm{hi}}$, the first whose sort key exceeds $c_{\mathrm{hi}}$. A boundary is an integer position in $\{0,\ldots,|A|\}$; position $|A|$ means insertion after the last entry.

For either search, write $c\in\mathbb R$ for its input sort key and $r$ for the required insertion position. Use comparison $\triangleleft$ as $<$ for the lower boundary and $\leq$ for the upper boundary. Writing $A[j].c$ for the sort key at array position $j$, the number of entries preceding the boundary is
\begingroup
\predisplaypenalty=10000
\begin{equation}
r=|\{j\in\{0,\ldots,|A|-1\}:A[j].c\mathrel{\triangleleft}c\}|.
  \label{eq:app-boundary}
\end{equation}
\endgroup

Because $A$ is sorted by sort key, these entries form a prefix. Thus a key comparison tells which side of insertion position $r$ contains position $j$:
\begin{equation}
A[j].c\mathrel{\triangleleft}c\ \Longleftrightarrow\ j<r
\qquad(0\leq j<|A|).
  \label{eq:app-boundary-prefix}
\end{equation}

For a boundary within the stored key range, Section~\ref{sec:learned-access} binary-searches position models $M$ of the selected view $W$ for the first segment whose last sort key is at least $c$. That segment supplies prediction function $\widehat r$, length $L$, and base offset $b$. Its predicted integer position in $A$ is
\begin{equation}
p(c)=b+\left\lfloor\min\{L-1,\max\{0,\widehat r(c)\}\}\right\rfloor.
  \label{eq:app-position-recall}
\end{equation}

The segment's stored error $\varepsilon$ controls the initial radius $\varepsilon+2$ (Equation~\ref{eq:prediction-window}). A query key may be absent from the segment or lie beside a repeated-key run, so GLI checks both ends of the probe and expands before binary refinement. The following lemma proves that these checks enclose the required insertion position $r$.

\begin{lemma}[Checked boundary search]
\label{lem:app-boundary}
For either boundary comparison, the search in Section~\ref{sec:learned-access} returns insertion position $r$ defined by Equation~\ref{eq:app-boundary}, including for unseen keys and repeated keys spanning multiple model segments.
\end{lemma}

\begin{proof}
\textbf{(1) Expansion terminates.} An empty base array returns $r=0$; a key strictly below or above all stored keys returns $0$ or $|A|$. Otherwise, $0\leq p(c)<|A|$. Write $[r_L,r_R)$ for the current probe. After $t\in\mathbb Z_{\geq0}$ radius-expansion steps, capped at the full array, the probe contains
\begin{equation}
\begin{aligned}
&\bigl[\max\{0,p(c)-2^t(\varepsilon+2)\},\\
&\qquad\min\{|A|,p(c)+2^t(\varepsilon+2)\}\bigr)
\subseteq[r_L,r_R).
\end{aligned}
  \label{eq:app-expanding-bracket}
\end{equation}

A radius of at least $|A|$ covers the array, so
\begin{equation}
t\geq\left\lceil\log_2\max\left\{1,\frac{|A|}{\varepsilon+2}\right\}\right\rceil
\ \Longrightarrow\ \text{probe}=[0,|A|).
  \label{eq:app-expansion-termination}
\end{equation}

At the full-array probe, neither outside entry exists, so both endpoint checks pass. Thus expansion always reaches a checked probe in finitely many steps.

\textbf{(2) The checks enclose $r$.} Let $[r_L,r_R)$ be a probe that passes both outside checks. The prefix property in Equation~\ref{eq:app-boundary-prefix} gives
\begin{equation}
\begin{aligned}
r_L=0\ \text{or}\ A[r_L-1].c\mathrel{\triangleleft}c
 &\ \Longrightarrow\ r_L\leq r,\\
r_R=|A|\ \text{or}\ \neg(A[r_R].c\mathrel{\triangleleft}c)
 &\ \Longrightarrow\ r\leq r_R.
\end{aligned}
  \label{eq:app-bracket}
\end{equation}

\textbf{(3) Refinement returns $r$.} Start from the checked interval $r_L\leq r\leq r_R$. While $r_L<r_R$, choose midpoint $r_m=\lfloor(r_L+r_R)/2\rfloor$. By Equation~\ref{eq:app-boundary-prefix}, a true midpoint comparison gives $r_m<r$; a false comparison gives $r\leq r_m$. We therefore update the endpoints by
\begin{equation}
(r_L,r_R)\gets
\begin{cases}
(r_m+1,r_R),&A[r_m].c\mathrel{\triangleleft}c,\\
(r_L,r_m),&\text{otherwise}
\end{cases}.
  \label{eq:app-binary-transition}
\end{equation}

Each update preserves containment and at least halves the integer interval width. The endpoints therefore coincide after finitely many steps, with $r_L=r_R=r$, which the search returns.
\end{proof}

Applying Lemma~\ref{lem:app-boundary} with $<$ and $\leq$ gives the exact scan interval $[r_{\mathrm{lo}},r_{\mathrm{hi}})$. No proof step requires query key $c$ to occur in $A$ or equal keys to lie in one segment. In Figure~\ref{fig:property-model}, $p(1990)=2$ and $\varepsilon=2$ first probe all six entries, then refine to $[2,4)$.

\subsection{Soundness and Completeness}
\label{app:property-result}

We combine the entry coverage of Appendix~\ref{app:property-state} with the boundary lemma. Let $R$ be the element set returned by Algorithm~\ref{alg:property-access}; we prove $R=f_{\mathrm p}(X,a,Y)$.

\begin{theorem}[Current property results]
\label{thm:app-property}
Suppose the selected view $W$ represents all possible matches in $X$ and satisfies Equation~\ref{eq:app-view-invariant}. For the equality and numeric/date range mappings in Appendix~\ref{app:property-state}, Algorithm~\ref{alg:property-access} returns exactly $f_{\mathrm p}(X,a,Y)$.
\end{theorem}

\begin{proof}
\textbf{(1) Base and delta entries.} Let $A_Y$ contain unsuppressed base entries in the query interval and $D_Y$ its delta entries. Lemma~\ref{lem:app-boundary} gives
\begingroup
\predisplaypenalty=10000
\begin{equation}
\begin{aligned}
A_Y&=\{(c,i_x)\in A:i_x\notin\operatorname{dom}(H),\ c_{\mathrm{lo}}\leq c\leq c_{\mathrm{hi}}\},\\
D_Y&=\{(c,i_x)\in D:c_{\mathrm{lo}}\leq c\leq c_{\mathrm{hi}}\}.
\end{aligned}
  \label{eq:app-match-sources}
\end{equation}
\endgroup

\textbf{(2) Every match is returned.} Equation~\ref{eq:app-encoding-coverage} places each match's current entry in the interval. Equation~\ref{eq:app-visible-entries} then places that entry in $A_Y$ or $D_Y$, so the query reads it. Its scope and value checks pass:
\begin{equation}
\begin{aligned}
&x\in f_{\mathrm p}(X,a,Y)\ \Longrightarrow\ x\in X,\quad P(x,a)\in Y\\
&\quad\Longrightarrow\ \exists(c,i_x)\in U:\ c_{\mathrm{lo}}\leq c\leq c_{\mathrm{hi}}\\
&\quad\Longrightarrow\ (c,i_x)\in A_Y\cup D_Y\\
&\quad\Longrightarrow\ \text{the current record of }x\text{ is read}\\
&\quad\Longrightarrow\ x\in R.
\end{aligned}
  \label{eq:app-property-completeness}
\end{equation}

\textbf{(3) Every returned element matches.} Exact scope and original-value checks give the reverse inclusion:
\begin{equation}
\begin{gathered}
x\in R\ \Longrightarrow\ x\in X\ \land\ P(x,a)\in Y
\ \Longrightarrow\ x\in f_{\mathrm p}(X,a,Y),\\
\therefore\quad R=f_{\mathrm p}(X,a,Y).
\end{gathered}
  \label{eq:app-property-soundness}
\end{equation}

\textbf{(4) No duplicate contribution.} Delta identifiers occur in hash map $H$, so their old base entries are suppressed. Each of $A_Y$ and $D_Y$ contains at most one entry per identifier:
\begin{equation}
\begin{gathered}
\{i_x:(c,i_x)\in A_Y\}\cap\{i_x:(c,i_x)\in D_Y\}=\varnothing,\\
|\{(c,i_x)\in A_Y\cup D_Y\}|\leq1\quad\text{for each }i_x.
\end{gathered}
  \label{eq:app-property-uniqueness}
\end{equation}

Each match contributes once, establishing both the returned set and its exact count $|R|$. Appendix~\ref{app:query-costs} gives their output costs.
\end{proof}

\subsection{Traversal, Local Filtering, and Ranking}
\label{app:composition}

We now prove the compositions in Sections~\ref{sec:composition}--\ref{sec:ranked-search}. We assume current adjacency reads, established after updates by Appendix~\ref{app:update-invariant}.

\begin{proposition}[Query composition]
\label{prop:app-composition}
With current property entries and adjacency, bounded-hop traversal, incident-edge filtering, and exact ranking return the query results defined in Section~\ref{sec:queries-changes}.
\end{proposition}

\begin{proof}
\textbf{(1) Bounded-hop traversal.} Recall inputs $f_{\mathrm n}(S,\ell,h)$: starting vertices $S\subseteq V$ have common label $\ell_S$, requested edge label $\ell$ is followed in either direction, and integer $h\geq1$ limits the hops. The current-neighbor set $\mathrm{Adj}_\ell(u)$ contains vertices joined to $u$ by an incoming or outgoing edge labeled $\ell$. With frontier $F_j\subseteq V$ and visited set $T_j\subseteq V$, Section~\ref{sec:composition} uses
\begin{equation}
\begin{aligned}
F_0&=T_0=S,\\
F_{j+1}&=\left(\bigcup_{u\in F_j}\mathrm{Adj}_{\ell}(u)\right)\setminus T_j,\\
T_{j+1}&=T_j\cup F_{j+1}\qquad(0\leq j<h).
\end{aligned}
  \label{eq:app-hop-recurrence}
\end{equation}

Let $d_\ell(S,v)$ be the fewest $\ell$-labeled edges from $S$ to vertex $v$, following incoming or outgoing edges, with $+\infty$ for an unreachable vertex. We prove that the recurrence maintains
\begin{equation}
\begin{aligned}
T_j&=\{v:d_{\ell}(S,v)\leq j\},\\
F_j&=\{v:d_{\ell}(S,v)=j\}.
\end{aligned}
  \label{eq:app-hop-invariant}
\end{equation}

The base case is $T_0=F_0=S$. Assuming the invariant at step $j$, the next frontier satisfies
\begin{equation}
\begin{aligned}
v\in F_{j+1}
&\ \Longrightarrow\ (\exists u\in F_j:\ v\in\mathrm{Adj}_{\ell}(u))\ \land\ v\notin T_j\\
&\ \Longrightarrow\ j<d_{\ell}(S,v)\leq j+1\ \Longrightarrow\ d_{\ell}(S,v)=j+1.
\end{aligned}
  \label{eq:app-hop-forward}
\end{equation}

For the reverse inclusion, take the predecessor on a shortest permitted path:
\begin{equation}
\begin{gathered}
\begin{aligned}
&d_{\ell}(S,v)=j+1\ \Longrightarrow\ \exists u:\ d_{\ell}(S,u)=j,\ v\in\mathrm{Adj}_{\ell}(u)\\
&\quad\Longrightarrow\ v\in\left(\bigcup_{u\in F_j}\mathrm{Adj}_{\ell}(u)\right)\setminus T_j=F_{j+1},
\end{aligned}\\[2pt]
T_{j+1}=T_j\cup F_{j+1}=\{v:d_{\ell}(S,v)\leq j+1\}.
\end{gathered}
  \label{eq:app-hop-reverse}
\end{equation}

The final label filter therefore returns
\begin{equation}
\begin{aligned}
&\{v\in T_h\setminus S:\lambda(v)=\ell_S\}\\
&\quad=\{v\in V\setminus S:d_{\ell}(S,v)\leq h,\lambda(v)=\ell_S\}\\
&\quad=f_{\mathrm n}(S,\ell,h).
\end{aligned}
  \label{eq:app-hop-output}
\end{equation}

Intermediate labels remain unrestricted. Sets remove duplicates from cycles, self-loops, and parallel edges; empty $S$ returns before label inference.

\textbf{(2) Incident-edge selection.} The local view covers current $\ell$-labeled edges incident to vertex $v$. Endpoint checks select outgoing ($\delta=+$) or incoming ($\delta=-$) scope $E_\ell^\delta(v)$. Theorem~\ref{thm:app-property} then gives
\begin{equation}
f_{\mathrm p}(E_{\ell}^{\delta}(v),a,Y)
=\{e\in E_{\ell}^{\delta}(v):P(e,a)\in Y\}
=f_{\mathrm e}^{\delta}(v,\ell,a,Y).
  \label{eq:app-local-composition}
\end{equation}

Endpoint checks also handle self-loops; parallel edges remain distinct through their identifiers $i_e$.

\textbf{(3) Top-$k$ ranking.} For ranking inputs $(X,\sigma,k)$, exact score evaluation and sorting by $(\sigma(x),i_x)$ return the first $\min\{k,|X|\}$ elements required by Equation~\ref{eq:ranked-query}, including its identifier tie rule.
\end{proof}

The recurrence holds for finite $h\geq1$; the implementation and experiments use one/two hops. Learning accelerates selection and local filtering. Pruning general score evaluation needs a valid bound, as supplied for graph-distance $k$NN in Appendix~\ref{app:knn}.

\section{Correctness of Candidate Access and Exact Graph-Distance Search}
\label{app:knn}

In this appendix, we prove candidate coverage, distance bounds, and safe stopping for Sections~\ref{sec:ranked-search}--\ref{sec:guided-access}. The finite current graph $G$ has nonnegative edge weights $w$ and coordinates $z$; their domains and query inputs are
\begin{equation}
\begin{aligned}
\text{Query:}\quad &\mathcal O\subseteq V,\quad q\in V,\quad k\in\mathbb Z_{\geq1},\\
\text{Graph state:}\quad &w:E\to\mathbb R_{\geq0},\quad z:V\to\mathbb R^2.
\end{aligned}
  \label{eq:app-knn-contract}
\end{equation}

Query scope $\mathcal O$ and coordinates remain current during the query. The target $f_{\mathrm{nn}}(\mathcal O,q,k)$ contains up to $k$ reachable vertices, ordered by graph distance and identifier.

\subsection{From a Coordinate Range to Morton Intervals}
\label{app:morton}

AccessCandidates$(\mathcal O,Q)$ in Section~\ref{sec:guided-access} must retrieve the vertices in query scope $\mathcal O$ whose coordinates lie in closed square $Q$. Morton sort keys interleave coordinate bits, so we first map real coordinates to an integer grid. At stored bit depth $B\geq1$, maps $g_x,g_y$ preserve coordinate order: increasing a coordinate cannot decrease its grid coordinate. Their domains and the grid point of vertex $o\in\mathcal O$ are
\begin{equation}
\begin{gathered}
g_x,g_y:\mathbb R\to\{0,\ldots,2^B-1\},\\
(x,y)=(g_x(z(o)_x),g_y(z(o)_y)).
\end{gathered}
  \label{eq:app-quantizers}
\end{equation}

Here $z(o)_x,z(o)_y$ are the horizontal and vertical coordinates of vertex $o$. Write the bits of its grid coordinates as $x_j,y_j\in\{0,1\}$, with $j=0$ the least significant bit. Figure~\ref{fig:guided-access}'s convention puts horizontal bits at even positions, giving sort key 26 for $(4,3)$ under the following interleaving:
\begin{equation}
c=\operatorname{Morton}(x,y)=\sum_{j=0}^{B-1}(x_j2^{2j}+y_j2^{2j+1}).
  \label{eq:app-morton-key}
\end{equation}

Write the square as $Q=[x_{\mathrm{lo}},x_{\mathrm{hi}}]\times[y_{\mathrm{lo}},y_{\mathrm{hi}}]$. Applying the coordinate-to-grid maps to its endpoints gives the set $R_Q$ of integer grid points to cover:
\begin{equation}
R_Q=\bigl([g_x(x_{\mathrm{lo}}),g_x(x_{\mathrm{hi}})]
\times[g_y(y_{\mathrm{lo}}),g_y(y_{\mathrm{hi}})]\bigr)\cap\mathbb Z^2.
  \label{eq:app-grid-rectangle}
\end{equation}

For a vertex inside $Q$, coordinate-wise monotonicity proves that its grid point lies in $R_Q$:
\begin{equation}
\begin{aligned}
z(o)\in Q\ \Longrightarrow\;&g_x(x_{\mathrm{lo}})\leq g_x(z(o)_x)\leq g_x(x_{\mathrm{hi}}),\\
 &g_y(y_{\mathrm{lo}})\leq g_y(z(o)_y)\leq g_y(y_{\mathrm{hi}})\\
\Longrightarrow\;&(g_x(z(o)_x),g_y(z(o)_y))\in R_Q.
\end{aligned}
  \label{eq:app-quantization-coverage}
\end{equation}

Different coordinates may map to the same grid point. Checks of original coordinates remove extra vertices introduced by this mapping.

The grid rectangle $R_Q$ can occupy several separated ranges in Morton order. Algorithm~\ref{alg:app-morton}, MortonIntervals$(R_Q)$, converts this rectangle into pairwise disjoint integer intervals $\mathcal I$ using the stored bit depth $B$ and coordinate-bit order. AccessCandidates searches these intervals in the candidate base; Appendix~\ref{app:candidate-windows} proves that its learned probes cover their entries.

We obtain these intervals by recursively dividing the grid into four quadrants. After $j$ subdivisions, where $0\leq j\leq B$, a cell's grid-point set $Z$ fixes the first $2j$ bits of every Morton sort key in that cell. Read as an integer, this common prefix is $c_{\mathrm{pre}}$. The full grid starts with $j=0$ and $c_{\mathrm{pre}}=0$; a child quadrant appends two bits $d\in\{0,1,2,3\}$, giving prefix $4c_{\mathrm{pre}}+d$.

Procedure \textsc{Visit}$(Z,c_{\mathrm{pre}},j)$ discards a cell only when it has no grid point in common with $R_Q$, that is, $Z\cap R_Q=\varnothing$. It emits the cell's entire key interval when $Z\subseteq R_Q$; otherwise it visits the four child quadrants. Each grid point belongs to exactly one child.

\begin{lemma}[Morton coverage]
\label{lem:app-morton}
Every vertex $o\in\mathcal O$ represented by a base entry at its current coordinates in $Q$ has a sort key in $\bigcup_{I\in\mathcal I}I$.
\end{lemma}

\begin{proof}
\textbf{(1) Cell image.} A depth-$j$ cell $Z$ fixes $2j$ prefix bits and leaves $2(B-j)$ bits free. Its Morton-key set $I(Z)$ is therefore
\begin{equation}
\begin{aligned}
I(Z)&=\{\operatorname{Morton}(x,y):(x,y)\in Z\}\\
&=\bigl[c_{\mathrm{pre}}4^{B-j},(c_{\mathrm{pre}}+1)4^{B-j}-1\bigr]\cap\mathbb Z.
\end{aligned}
  \label{eq:app-cell-image}
\end{equation}

Its four children $Z_0,\ldots,Z_3$ are pairwise disjoint and cover $Z$. Their Morton-key sets are also pairwise disjoint and cover $I(Z)$. Writing $\uplus$ for disjoint union gives
\begin{equation}
Z=\biguplus_{d=0}^{3}Z_d,\qquad I(Z)=\biguplus_{d=0}^{3}I(Z_d).
  \label{eq:app-morton-child-partition}
\end{equation}

\textbf{(2) Follow the recursive cases.} Let $\mathcal I_Z$ contain the intervals emitted by \textsc{Visit} on cell $Z$. The procedure's three cases give
\begin{equation}
\bigcup_{I\in\mathcal I_Z}I=
\begin{cases}
\varnothing,&Z\cap R_Q=\varnothing,\\
I(Z),&Z\subseteq R_Q,\\
\displaystyle\bigcup_{d=0}^{3}\ \bigcup_{I\in\mathcal I_{Z_d}}I,&\text{otherwise}.
\end{cases}
  \label{eq:app-morton-recursion}
\end{equation}

\textbf{(3) Prove coverage from leaves to root.} At depth $B$, cell $Z$ is a single grid point. The first two cases emit its key exactly when that point lies in $R_Q$. Now assume the same coverage equality for each child $Z_d$ of a partially covered cell at depth $j<B$. Substituting the child equalities into the recursive case gives
\begingroup
\predisplaypenalty=10000
\begin{equation}
\begin{aligned}
\bigcup_{I\in\mathcal I_Z}I
 &=\bigcup_{d=0}^{3}\ \bigcup_{I\in\mathcal I_{Z_d}}I\\
 &=\bigcup_{d=0}^{3}\{\operatorname{Morton}(x,y):(x,y)\in Z_d\cap R_Q\}\\
 &=\{\operatorname{Morton}(x,y):(x,y)\in Z\cap R_Q\}.
\end{aligned}
  \label{eq:app-morton-inductive-step}
\end{equation}
\endgroup

Thus coverage for the four children proves coverage for their parent. Repeating this step from depth $B$ up to the full-grid root at depth 0 proves
\begingroup
\predisplaypenalty=10000
\begin{equation}
\bigcup_{I\in\mathcal I}I
 =\{\operatorname{Morton}(x,y):(x,y)\in R_Q\}.
  \label{eq:app-morton-cover}
\end{equation}
\endgroup

Equation~\ref{eq:app-quantization-coverage} places every encoded vertex in $Q$ inside $R_Q$, completing coverage. The recursion stops after at most $B$ subdivisions per branch. Emitted cells are pairwise disjoint because an emitted cell is never subdivided; coalescing adjacent intervals preserves their union.
\end{proof}

\textbf{Worked range.} Use Figure~\ref{fig:guided-access}'s three-bit unit grid, with $g_x(u)=g_y(u)=\lfloor u\rfloor$ on $0\leq u<8$. For $z(q)=(2.2,3.65)$ and $\rho=2$, $Q=[0.2,4.2]\times[1.65,5.65]$, so $R_Q=[0,4]\times[1,5]$. Decomposition gives
\begin{equation}
\begin{aligned}
\mathcal I=\{&[2,3],[6,15],[18,18],[24,24],\\
 &[26,26],[32,39],[48,48],[50,50]\}.
\end{aligned}
  \label{eq:app-morton-example}
\end{equation}

Vertices $a,d,c$ have sort keys 12, 26, 48 and lie in $Q$; $b$ has sort key 27 and lies outside. Any other retrieved vertex still needs coordinate and current-membership checks.

\begin{algorithm}[tb]
  \caption{MortonIntervals$(R_Q)$}
  \label{alg:app-morton}
  \small
  \begin{algorithmic}[1]
    \Require Grid rectangle $R_Q$, stored bit depth $B$ and coordinate-bit order
    \State $\mathcal I\gets\varnothing$
    \State \Call{Visit}{$[0,2^B-1]^2\cap\mathbb Z^2,0,0$}
    \State Sort $\mathcal I$ by lower endpoint; coalesce adjacent intervals
    \State \Return $\mathcal I$
    \Procedure{Visit}{$Z,c_{\mathrm{pre}},j$}
      \If{$Z\cap R_Q=\varnothing$} \State \Return \EndIf
      \If{$Z\subseteq R_Q$ or $j=B$}
        \State $c_{\mathrm{lo}}\gets c_{\mathrm{pre}}\,2^{2(B-j)}$
        \State $c_{\mathrm{hi}}\gets(c_{\mathrm{pre}}+1)2^{2(B-j)}-1$
        \State Add $[c_{\mathrm{lo}},c_{\mathrm{hi}}]$ to $\mathcal I$
      \Else
        \For{each quadrant $Z'$ of $Z$ with two-bit suffix $d$}
          \State \Call{Visit}{$Z',4c_{\mathrm{pre}}+d,j+1$}
        \EndFor
      \EndIf
    \EndProcedure
  \end{algorithmic}
\end{algorithm}

\subsection{Coverage of Learned Candidate Windows}
\label{app:candidate-windows}

The Morton intervals identify the sort keys to read. We next prove that the learned probe in each overlapping segment contains every entry with one of those keys. A nonempty candidate segment has length $L$, keys $c_0\leq\cdots\leq c_{L-1}$, and local positions $0,\ldots,L-1$. Its model $\widehat r(c)=mc+\beta$ uses real slope $m$ and intercept $\beta$, fitted to all entries. The stored integer errors from Equation~\ref{eq:candidate-errors} are
\begin{equation}
\begin{aligned}
\varepsilon_L&=\left\lceil\max_j\max\{0,\widehat r(c_j)-j\}\right\rceil,\\
\varepsilon_R&=\left\lceil\max_j\max\{0,j-\widehat r(c_j)\}\right\rceil.
\end{aligned}
  \label{eq:app-candidate-errors-recall}
\end{equation}

For a query interval $[c_{\mathrm{lo}},c_{\mathrm{hi}}]$ overlapping this segment, the inclusive local probe span from Equation~\ref{eq:candidate-span} is
\begin{equation}
\left[\lfloor\widehat r(c_{\mathrm{lo}})\rfloor-\varepsilon_L,\quad
\lceil\widehat r(c_{\mathrm{hi}})\rceil+\varepsilon_R\right].
  \label{eq:app-candidate-span-recall}
\end{equation}

Intersect this inclusive span with local positions $[0,L-1]$. Adding the segment's base offset $b$, its first position in the partition's array, then gives the positions to probe in that array. The all-entry fit here differs from property views' endpoint fit (Section~\ref{sec:learned-organization}).

\begin{lemma}[Monotone fit and interval containment]
\label{lem:app-candidate-window}
The fitted slope satisfies $m\geq0$. Every stored key $c_j\in[c_{\mathrm{lo}},c_{\mathrm{hi}}]$ has local position $j$ inside the clipped span of Equation~\ref{eq:app-candidate-span-recall}.
\end{lemma}

\begin{proof}
\textbf{(1) Nonnegative slope.} When all keys are equal, the construction sets $m=0$. Otherwise, write $\bar c=L^{-1}\sum_jc_j$ and $\bar j=(L-1)/2$ for the mean key and mean local position. The least-squares slope is
\begin{equation}
m=\frac{\sum_j(c_j-\bar c)(j-\bar j)}{\sum_j(c_j-\bar c)^2},\qquad
\sum_j(c_j-\bar c)^2>0.
  \label{eq:app-slope-formula}
\end{equation}

The numerator is nonnegative because $(c_i-c_j)(i-j)\geq0$ for every pair:
\begin{equation}
\begin{aligned}
\sum_j(c_j-\bar c)(j-\bar j)
 &=\sum_jc_jj-L\bar c\bar j\\
 &=\frac{2L\sum_jc_jj-2(\sum_i c_i)(\sum_jj)}{2L}\\
 &=\frac{1}{2L}\sum_{i,j}(c_i-c_j)(i-j)\geq0.
\end{aligned}
  \label{eq:app-nonnegative-slope}
\end{equation}

Together with the positive denominator in Equation~\ref{eq:app-slope-formula}, this proves $m\geq0$. Hence prediction $\widehat r(c)=mc+\beta$ cannot decrease as the sort key $c$ increases.

\textbf{(2) Entry containment.} For a matching key ${c_j\in[c_{\mathrm{lo}},c_{\mathrm{hi}}]}$, combine its stored error bounds with monotonicity:
\begin{equation}
\begin{gathered}
\widehat r(c_{\mathrm{lo}})-\varepsilon_L\leq\widehat r(c_j)-\varepsilon_L\leq j,\\
j\leq\widehat r(c_j)+\varepsilon_R\leq\widehat r(c_{\mathrm{hi}})+\varepsilon_R.
\end{gathered}
  \label{eq:app-candidate-containment}
\end{equation}

Outward rounding and clipping preserve this chain for every integer ${j\in[0,L-1]}$:
\begin{equation}
\max\{0,\lfloor\widehat r(c_{\mathrm{lo}})\rfloor-\varepsilon_L\}
\leq j\leq\min\{L-1,\lceil\widehat r(c_{\mathrm{hi}})\rceil+\varepsilon_R\}.
  \label{eq:app-rounded-containment}
\end{equation}

Adding base offset $b$ preserves containment in the partition's array. The proof uses stored-entry residual bounds and monotonicity; the query endpoints themselves need not occur in the segment. It also covers constant-key segments and segments retained at the minimum allowed splitting size.
\end{proof}

We next combine base coverage with searchable pending changes and current membership/coordinate checks.

\begin{proposition}[Complete candidate access]
\label{prop:app-candidate-access}
Suppose current candidate entries are searchable, their models satisfy Lemma~\ref{lem:app-candidate-window}, and every box used to skip a partition encloses its current coordinates. Then AccessCandidates$(\mathcal O,Q)$ with current-membership and exact coordinate checks returns $\{o\in\mathcal O:z(o)\in Q\}$.
\end{proposition}

\begin{proof}
\textbf{(1) Base and pending entries.} Let $\mathcal O_{\mathrm b}$ contain vertices represented by unsuppressed base entries at their current coordinates. The remaining vertices form $\mathcal O_{\mathrm d}$ and must be represented by searchable pending entries. With $R$ the returned vertex set, the two vertex sets partition the current query scope:
\begin{equation}
\mathcal O=\mathcal O_{\mathrm b}\uplus\mathcal O_{\mathrm d}.
  \label{eq:app-candidate-source-partition}
\end{equation}

\textbf{(2) Base coverage.} An enclosing box cannot exclude a vertex inside $Q$. A fully covered partition is read directly; otherwise access visits all overlapping intervals and segments, including equal boundary keys. For a remaining base vertex $o$ with key $c_j$ at local position $j$, Lemmas~\ref{lem:app-morton} and~\ref{lem:app-candidate-window} give
\begin{equation}
\begin{aligned}
&o\in\mathcal O_{\mathrm b},\ z(o)\in Q\ \Longrightarrow\ \exists I\in\mathcal I:\ c_j\in I\\
&\quad\Longrightarrow\ j\text{ is inside the probe for }I\\
&\quad\Longrightarrow\ (c_j,i_o)\text{ is read after key refinement}\\
&\quad\Longrightarrow\ \text{membership and coordinate checks pass}\\
&\quad\Longrightarrow\ o\in R.
\end{aligned}
  \label{eq:app-base-candidate-chain}
\end{equation}

\textbf{(3) Pending coverage.} Pending entries are read in addition to the base partitions. Their current-membership and coordinate checks retain every vertex of $\mathcal O_{\mathrm d}$ inside $Q$. Together with step (2), this gives
\begin{equation}
\begin{gathered}
\{o\in\mathcal O_{\mathrm d}:z(o)\in Q\}\subseteq R,\\
\begin{aligned}
\{o\in\mathcal O:z(o)\in Q\}
&=\{o\in\mathcal O_{\mathrm b}:z(o)\in Q\}\\
&\quad\cup\{o\in\mathcal O_{\mathrm d}:z(o)\in Q\}\subseteq R.
\end{aligned}
\end{gathered}
  \label{eq:app-candidate-union}
\end{equation}

\textbf{(4) Soundness.} Exact checks of membership and coordinates give the reverse inclusion:
\begin{equation}
\begin{gathered}
o\in R\ \Longrightarrow\ o\in\mathcal O\ \land\ z(o)\in Q,\\
R=\{o\in\mathcal O:z(o)\in Q\}.
\end{gathered}
  \label{eq:app-candidate-soundness}
\end{equation}

The union is by identifier, so duplicate physical reads do not duplicate returned vertices.
\end{proof}

The search in Algorithm~\ref{alg:topk} accumulates accessed vertices in $C\subseteq\mathcal O$. Its stopping proof needs every vertex inside the current square, but allows additional current vertices in $C$. The required coverage is
\begin{equation}
\{o\in\mathcal O:z(o)\in Q\}\subseteq C\subseteq\mathcal O.
  \label{eq:app-access-contract}
\end{equation}

\subsection{Admissible Distance Bounds}
\label{app:distance-bounds}

Candidate coverage identifies which vertices remain unseen. To exclude these vertices from the answer, we next bound their graph distances using coordinates. Recall that $\Pi(q,o)$ is the set of directed paths from query vertex $q$ to vertex $o$, and $w(e)\geq0$ is the current weight of edge $e$. Their graph distance is
\begin{equation}
d_G(q,o)=\min_{\pi\in\Pi(q,o)}\sum_{e\in\pi}w(e).
  \label{eq:app-distance-recall}
\end{equation}

An empty path set gives distance $+\infty$. Stored factor $\gamma\geq0$ must satisfy the current-edge condition of Equation~\ref{eq:edge-bound}:
\begin{equation}
w(e)\geq\gamma\|z(u)-z(v)\|_2\quad\bigl(e=(i_e,u,v)\in E\bigr).
  \label{eq:app-edge-bound-recall}
\end{equation}

For nonempty group $X'\subseteq\mathcal O$, closed rectangle $\operatorname{box}(X')$ encloses its coordinates; $\operatorname{dist}_2$ denotes minimum Euclidean distance to that box.

\begin{lemma}[Point and group bounds]
\label{lem:app-geometric-bound}
If every current edge satisfies Equation~\ref{eq:app-edge-bound-recall}, then $d_G(q,o)\geq\gamma\|z(q)-z(o)\|_2$. Every vertex in a nonempty group $X'\subseteq\mathcal O$ also satisfies
\begin{equation}
d_G(q,o)\geq\gamma\operatorname{dist}_2(z(q),\operatorname{box}(X'))\quad(o\in X').
  \label{eq:app-group-bound}
\end{equation}
\end{lemma}

\begin{proof}
\textbf{(1) Path bound.} For any path $\pi\in\Pi(q,o)$ with vertices $v_0=q,\ldots,v_t=o$, sum the edge bounds and apply the triangle inequality:
\begin{equation}
\begin{aligned}
\sum_{e\in\pi}w(e)
&\geq\gamma\sum_{j=1}^{t}\|z(v_j)-z(v_{j-1})\|_2\\
&\geq\gamma\left\|\sum_{j=1}^{t}(z(v_j)-z(v_{j-1}))\right\|_2\\
&=\gamma\|z(o)-z(q)\|_2.
\end{aligned}
  \label{eq:app-path-bound}
\end{equation}

Minimizing over paths proves the point bound; an empty path set has distance $+\infty$.

\textbf{(2) Group bound.} Since $z(o)\in\operatorname{box}(X')$, minimizing over box points $\xi$ gives
\begin{equation}
\begin{aligned}
d_G(q,o)&\geq\gamma\|z(q)-z(o)\|_2\\
&\geq\gamma\min_{\xi\in\operatorname{box}(X')}\|z(q)-\xi\|_2\\
&=\gamma\operatorname{dist}_2(z(q),\operatorname{box}(X')).
\qedhere
\end{aligned}
  \label{eq:app-group-bound-derivation}
\end{equation}
\end{proof}

Zero geometric length adds no constraint. A zero-weight edge of positive length forces $\gamma=0$, also valid when no positive-length edge exists. These cases weaken pruning only; paths may leave $Q$, and disconnected graphs remain covered.

\textbf{Unseen vertices.} For the closed square $Q$ centered at $z(q)$ with half-width $\rho>0$, coverage puts every unseen $o\in\mathcal O\setminus C$ outside $Q$. With $\|\cdot\|_\infty$ the maximum absolute coordinate, the common bound is $\eta=\gamma\rho$:
\begin{equation}
\begin{gathered}
o\in\mathcal O\setminus C\ \Longrightarrow\ z(o)\notin Q
\ \Longrightarrow\ \|z(o)-z(q)\|_\infty>\rho,\\
d_G(q,o)\geq\gamma\|z(o)-z(q)\|_2
\geq\gamma\|z(o)-z(q)\|_\infty\geq\gamma\rho=\eta.
\end{gathered}
  \label{eq:app-outside-bound}
\end{equation}

\subsection{Exact Evaluation and Safe Stopping}
\label{app:exactness}

ExactTopK$(G,q,C,k)$ from Section~\ref{sec:ranked-search} evaluates distances on the current graph $G$ to accessed vertices $C\subseteq\mathcal O$. It returns up to $k$ reachable vertices together with their distances, in distance--identifier order. Let $C_{<\infty}$ be the reachable part of $C$; the answer's distance cutoff $\tau$ is
\begin{equation}
\begin{aligned}
C_{<\infty}&=\{o\in C:d_G(q,o)<\infty\},\\
\tau&=\begin{cases}
\text{$k$th distance in }C_{<\infty},&|C_{<\infty}|\geq k,\\
+\infty,&|C_{<\infty}|<k.
\end{cases}
\end{aligned}
  \label{eq:app-exact-cutoff}
\end{equation}

\textbf{Exact evaluation within $C$.} For Dijkstra search, let $V_{\mathrm s}\subseteq V$ be the settled vertices whose distances are final, and let $\widetilde d(v)$ be the tentative distance to vertex $v$. Initialize $V_{\mathrm s}=\varnothing$, $\widetilde d(q)=0$, and all other tentative distances to $+\infty$. Settling an unsettled vertex $u$ with minimum finite tentative distance relaxes every current outgoing edge by
\begin{equation}
\widetilde d(v)\gets\min\{\widetilde d(v),\widetilde d(u)+w(e)\}
\qquad(e=(i_e,u,v)\in E).
  \label{eq:app-dijkstra-cutoff}
\end{equation}

For nonnegative edge weights, Dijkstra search~\cite{dijkstra1959} settles each vertex at its exact distance: $\widetilde d(v)=d_G(q,v)$ for $v\in V_{\mathrm s}$.

Once at least $k$ vertices of $C$ are settled, let $\tau_{\mathrm s}$ be their $k$th smallest distance. With $\min\varnothing=+\infty$, continuing until the minimum unsettled tentative distance exceeds $\tau_{\mathrm s}$ completes every distance tie:
\begin{equation}
\min_{v\notin V_{\mathrm s}}\widetilde d(v)>\tau_{\mathrm s}
\ \Longrightarrow\ \{v:d_G(q,v)\leq\tau_{\mathrm s}\}\subseteq V_{\mathrm s}.
  \label{eq:app-dijkstra-tie-guard}
\end{equation}

To prove this implication, suppose an unsettled vertex $o$ has distance at most $\tau_{\mathrm s}$. The first unsettled vertex $v$ on a shortest path to $o$ was relaxed by its settled predecessor. This contradicts the guard:
\begin{equation}
\min_{u\notin V_{\mathrm s}}\widetilde d(u)
\leq\widetilde d(v)\leq d_G(q,o)\leq\tau_{\mathrm s}.
  \label{eq:app-dijkstra-contradiction}
\end{equation}

Consequently, all reachable vertices of $C$ that can enter the first $k$ positions have settled, including identifier ties. With $\operatorname{sort}(\cdot,d_G(q,\cdot))$ ordering by distance then identifier, the returned sequence satisfies
\begin{equation}
\begin{gathered}
\tau_{\mathrm s}=\tau,\\
\operatorname{sort}(C\cap V_{\mathrm s},d_G(q,\cdot))[:k]
=\operatorname{sort}(C_{<\infty},d_G(q,\cdot))[:k].
\end{gathered}
  \label{eq:app-dijkstra-answer}
\end{equation}

The strict guard includes zero-weight paths and cutoff ties. If the priority queue exhausts before $k$ vertices of $C$ settle, all reachable vertices have settled and the same ordering returns the smaller answer. Paths may leave $C$ and $\mathcal O$.

As in Section~\ref{sec:ranked-search}, GLI can accelerate exact evaluation with A* and ALT when their bounds are valid. A* uses lower bounds on remaining path cost to guide search; ALT derives bounds from cached distances to landmark vertices. These evaluators must return the same exact distance--identifier sequence: a skipped candidate needs a valid bound strictly above the cutoff or later evaluation.

\textbf{Completeness over $\mathcal O$.} Exact evaluation orders $C$ correctly. We use unseen bound $\eta$ to prove when this order is also complete over query scope $\mathcal O$.

\begin{lemma}[Safe stopping]
\label{lem:app-safe-stop}
If $\eta\leq d_G(q,o)$ for every unseen vertex $o\in\mathcal O\setminus C$ and $\eta>\tau$, the exact answer on $C$ equals the graph-distance query result $f_{\mathrm{nn}}(\mathcal O,q,k)$.
\end{lemma}

\begin{proof}
\textbf{(1) Establish a finite cutoff.} By Equation~\ref{eq:app-exact-cutoff}, the strict stopping test implies
\begin{equation}
\eta>\tau\ \Longrightarrow\ \tau<+\infty
\ \Longrightarrow\ |C_{<\infty}|\geq k.
  \label{eq:app-stop-finite}
\end{equation}

\textbf{(2) Order preservation.} Every returned $u$ and unseen $o\in\mathcal O\setminus C$ satisfy
\begin{equation}
d_G(q,u)\leq\tau<\eta\leq d_G(q,o).
  \label{eq:app-stop-order}
\end{equation}

Every returned vertex precedes every unseen vertex, including the identifier tie rule. Hence the vertex sequence returned by exact evaluation is
\begin{equation}
\operatorname{sort}(C_{<\infty},d_G(q,\cdot))[:k]=f_{\mathrm{nn}}(\mathcal O,q,k).
  \label{eq:app-stop-result}
\end{equation}

If fewer than $k$ reachable answers exist, the strict test cannot pass:
\begin{equation}
|C_{<\infty}|<k\ \Longrightarrow\ \tau=+\infty
\ \Longrightarrow\ \neg(\eta>\tau).
  \label{eq:app-stop-fewer}
\end{equation}

Complete access or full-scope exact evaluation is then required.
\end{proof}

Algorithm~\ref{alg:topk} enlarges square $Q$ across at most $t_{\max}$ rounds, then evaluates all of $\mathcal O$ if neither complete access nor safe stopping has returned. We prove this procedure correct and finite.

\begin{theorem}[Exact $k$NN search]
\label{thm:app-knn}
If candidate access satisfies Equation~\ref{eq:app-access-contract}, the current graph satisfies Equation~\ref{eq:app-edge-bound-recall}, and ExactTopK performs exact evaluation as above, Algorithm~\ref{alg:topk} terminates with $f_{\mathrm{nn}}(\mathcal O,q,k)$.
\end{theorem}

\begin{proof}
\textbf{(1) Preserve coverage after each round.} Let $C_j$ contain accessed vertices after round $j$, starting from $C_0=\varnothing$, and let $Q_j$ be that round's square. Proposition~\ref{prop:app-candidate-access} gives
\begin{equation}
\begin{gathered}
C_j=C_{j-1}\cup\operatorname{AccessCandidates}(\mathcal O,Q_j),\\
C_{j-1}\subseteq C_j\subseteq\mathcal O,\qquad
\{o\in\mathcal O:z(o)\in Q_j\}\subseteq C_j.
\end{gathered}
  \label{eq:app-round-invariant}
\end{equation}

\textbf{(2) Early returns.} Let $R_j$ be the vertex sequence in the output of ExactTopK$(G,q,C_j,k)$, with cutoff $\tau_j$ and unseen bound $\eta_j$ from Equation~\ref{eq:app-outside-bound}. Complete access or Lemma~\ref{lem:app-safe-stop} gives
\begin{equation}
\begin{aligned}
C_j=\mathcal O&\ \Longrightarrow\ R_j=f_{\mathrm{nn}}(\mathcal O,q,k),\\
\eta_j>\tau_j&\ \Longrightarrow\ R_j=f_{\mathrm{nn}}(\mathcal O,q,k).
\end{aligned}
  \label{eq:app-knn-return-cases}
\end{equation}

\textbf{(3) Finite fallback.} If neither test passes in $t_{\max}$ rounds, the fallback evaluates ExactTopK$(G,q,\mathcal O,k)$ and returns its vertex sequence. Defining $\mathcal O_{<\infty}=\{o\in\mathcal O:d_G(q,o)<\infty\}$, we obtain
\begin{equation}
\begin{gathered}
\operatorname{sort}(\mathcal O_{<\infty},d_G(q,\cdot))[:k]=f_{\mathrm{nn}}(\mathcal O,q,k),\\
\#\text{exact-evaluation calls}\leq t_{\max}+1.
\end{gathered}
  \label{eq:app-knn-fallback}
\end{equation}

Each exact call terminates on the finite graph, even for $\gamma=0$ or fewer than $k$ reachable vertices. Empty $\mathcal O$ returns an empty sequence.
\end{proof}

\textbf{Other partition orders.} For group-wise access, a candidate group $X'\subseteq\mathcal O$ is a nonempty set of current vertices read together, such as the live members of a persisted Morton-prefix partition; a pending addition may form a singleton group. When $C\ne\mathcal O$, let $\mathcal Q$ collect unread groups and let $\eta_{X'}$ lower-bound distances to every member of $X'$. The same stopping proof requires
\begin{equation}
\begin{gathered}
\mathcal O\setminus C\subseteq\bigcup_{X'\in\mathcal Q}X',\\
\eta_{X'}\leq\min_{o\in X'}d_G(q,o),\qquad
\eta=\min_{X'\in\mathcal Q}\eta_{X'}.
\end{gathered}
  \label{eq:app-policy-coverage}
\end{equation}

Unread groups must cover pending additions and individually skipped vertices. Enclosing boxes or singleton coordinates give valid group bounds by Lemma~\ref{lem:app-geometric-bound}; Lemma~\ref{lem:app-safe-stop} then applies. Full-scope access needs no geometric stopping test.

\section{Correctness of Dynamic Maintenance and Model Reuse}
\label{app:maintenance}

In this appendix, we prove that Section~\ref{sec:maintenance}'s updates preserve the query premises of Appendices~\ref{app:property} and~\ref{app:knn}. We cover property entries, consolidation, candidate coordinates, and distance bounds. A prime marks the state after a completed operation: for example, $H$ is the latest-change hash map before an update and $H'$ is the map afterward. Queries do not interleave with updates.

\subsection{Current Records, Adjacency, and Views}
\label{app:update-invariant}

For each affected view $W=(A,M,H,D)$, Algorithm~\ref{alg:update} first changes the graph record. It then derives the new sort key $c'$ from the current property value, or sets $c'=\bot$ if the element leaves the view's field or scope. The notation $H[i_x\mapsto c']$ inserts or replaces identifier $i_x$'s value. Before consolidation, the view changes by
\begin{equation}
\begin{aligned}
A'&=A,\qquad M'=M,\\
H'&=H[i_x\mapsto c'],\\
D'&=\bigl(D\setminus\{(c,i_x)\in D\}\bigr)
       \cup\{(c',i_x):c'\ne\bot\}.
\end{aligned}
  \label{eq:app-delta-transition}
\end{equation}

Let $ J^+(u)$ and $ J^-(v)$ contain stored outgoing and incoming edge identifiers, including bases and insertion buffers. Traversal requires each current edge $e=(i_e,u,v)$ to remain reachable through both endpoints:
\begin{equation}
e=(i_e,u,v)\in E
\ \Longrightarrow\ i_e\in J^+(u)\cap J^-(v).
  \label{eq:app-adjacency-coverage}
\end{equation}

Deleted edges may leave obsolete adjacency references. Current-record, endpoint, and label checks recover exactly the current edge sets for requested label $\ell$:
\begin{equation}
\begin{aligned}
\{e=(i_e,u,v)\in E:\ i_e\in J^+(u),\lambda(e)=\ell\}
 &=E_\ell^+(u),\\
\{e=(i_e,u,v)\in E:\ i_e\in J^-(v),\lambda(e)=\ell\}
 &=E_\ell^-(v).
\end{aligned}
  \label{eq:app-current-adjacency}
\end{equation}

\begin{lemma}[Completed updates]
\label{lem:app-update-visibility}
Construction and completed updates preserve the current-entry requirements of Appendix~\ref{app:property-state} and adjacency coverage in Equation~\ref{eq:app-adjacency-coverage}.
\end{lemma}

\begin{proof}
\textbf{(1) Initialization.} Algorithm~\ref{alg:build}, BuildGLI$(G,\mathcal F)$, extracts current field entries into base array $A$. Empty hash map $H$ and delta set $D$ give $U=A$; construction also creates both adjacency references per edge.

\textbf{(2) One identifier change.} Writing $H[i_x]\gets c'$ adds identifier $i_x$ to $H$ if absent, or replaces its previous value if present. Hence $\operatorname{dom}(H')=\operatorname{dom}(H)\cup\{i_x\}$. Let $i_y$ denote an arbitrary element identifier in this view. Substituting Equation~\ref{eq:app-delta-transition} into current entry set $U$ yields
\begin{equation}
\begin{aligned}
U'&=\{(c,i_y)\in A:i_y\notin\operatorname{dom}(H')\}\cup D'\\
&=\{(c,i_y)\in A:i_y\notin\operatorname{dom}(H),\ i_y\ne i_x\}\\
&\quad\cup\bigl(D\setminus\{(c,i_x)\in D\}\bigr)
 \cup\{(c',i_x):c'\ne\bot\}\\
&=\bigl(U\setminus\{(c,i_x)\in U\}\bigr)
 \cup\{(c',i_x):c'\ne\bot\}.
\end{aligned}
  \label{eq:app-visible-transition}
\end{equation}

Thus each identifier $i_y$ has the following sort keys after the change:
\begin{equation}
\{c:(c,i_y)\in U'\}=\begin{cases}
\{c'\},&i_y=i_x,\ c'\ne\bot,\\
\varnothing,&i_y=i_x,\ c'=\bot,\\
\{c:(c,i_y)\in U\},&i_y\ne i_x.
\end{cases}
  \label{eq:app-update-by-identifier}
\end{equation}

If $x$ remains in the indexed field and view scope, the first case stores exactly its current sort key. If it leaves, the second case removes its entry. The third case preserves every other element's entry. Thus Equation~\ref{eq:app-view-invariant} and identifier uniqueness survive replacement, deletion, and reinsertion of an entry. A change of property type removes the old field's entry and creates the new field's entry when indexed.

\textbf{(3) Affected structures.} Apply the replacement to every affected global/local view; newly needed views start empty. Inserting edge $e=(i_e,u,v)$ also adds both endpoint references:
\begin{equation}
 \begin{aligned}
J^{+\prime}(u)&=J^+(u)\cup\{i_e\},\\
J^{-\prime}(v)&=J^-(v)\cup\{i_e\}.
\end{aligned}
  \label{eq:app-adjacency-insert}
\end{equation}

Deleting edge $e$ removes it from $E$, so current-record checks reject its old references. Vertex deletion processes every incident edge; a self-loop has one local owner and both adjacency directions. Consolidation is treated next.
\end{proof}

\subsection{Consolidation and Selective Refitting}
\label{app:merge}

Consolidation replaces buffered changes by a new sorted base while retaining models whose local training data are unchanged. Algorithm~\ref{alg:app-merge}, MergeAndFit$(W)$, takes view $W=(A,M,H,D)$ and uses the stored integer segment limit $L_{\mathrm p}\geq1$. It returns base array $A'$ and position models $M'$. Each iteration merges one old segment with its assigned entries from ordered delta set $D$. The resulting entries form a consecutive portion of $A'$; they may be split into several new model segments.

Lines~3--6 handle an empty base. Otherwise, lines~9--11 assign pending entries in $(c,i_x)$ order, including entries beyond the old range in the last iteration. Lines~12--19 copy an unchanged segment or merge and fit its replacement entries. Hash map $H$ suppresses an entry's old position when its sort key changes. Empty outputs need no model. After MergeAndFit returns, Algorithm~\ref{alg:update} replaces $A,M$ together and clears $H,D$.

\begin{lemma}[Merge and model reuse]
\label{lem:app-merge}
MergeAndFit preserves the current entry set $U$. If a segment's entries and local positions are unchanged, its local prediction function and stored error remain valid after its base offset changes.
\end{lemma}

\begin{proof}
\textbf{(1) Merge equivalence.} If base array $A$ is empty, ordered delta set $D$ already sorts $U$. Otherwise, let $A_j$ be old segment $j$, $D_j$ its assigned delta entries, and $A'_j$ the sorted array replacing $A_j$. For the first segment, $D_j$ contains all delta entries no greater than its last entry in $(c,i_x)$ order. For each later segment except the last, $D_j$ contains entries greater than the preceding segment's last entry and no greater than its own last entry. The last segment receives every remaining delta entry; if there is only one segment, it receives all of $D$. Thus each base entry belongs to exactly one $A_j$ and each delta entry to exactly one $D_j$. The symbol $\biguplus$ denotes these disjoint unions:
\begin{equation}
A=\biguplus_{j=1}^{|M|}A_j,\qquad D=\biguplus_{j=1}^{|M|}D_j.
  \label{eq:app-merge-partition}
\end{equation}

Retaining unsuppressed entries and merging each $D_j$ gives the replacement arrays and their union:
\begingroup
\predisplaypenalty=10000
\begin{equation}
\begin{aligned}
A'_j&=\operatorname{sort}_{(c,i_x)}\!\left(
 \{(c,i_x)\in A_j:i_x\notin\operatorname{dom}(H)\}\cup D_j\right),\\
\bigcup_j A'_j
 &=\bigcup_j\{(c,i_x)\in A_j:i_x\notin\operatorname{dom}(H)\}
   \cup\bigcup_j D_j\\
 &=\{(c,i_x)\in A:i_x\notin\operatorname{dom}(H)\}\cup D=U.
\end{aligned}
  \label{eq:app-merge-union}
\end{equation}
\endgroup

The assignment also preserves order between replacement arrays: every entry assigned to a later old segment is greater in $(c,i_x)$ order than the preceding segment's last entry. This remains true when sort keys are equal because identifiers break ties. Concatenating the nonempty replacement arrays and clearing the pending state gives
\begin{equation}
A'=\operatorname{sort}_{(c,i_x)}(U),\qquad
H'=D'=\varnothing,\qquad U'=U.
  \label{eq:app-merge-equivalence}
\end{equation}

\textbf{(2) Reuse bound.} For an unchanged segment, let $b,b'$ be its old and new base offsets. The net number $\Delta b$ of preceding insertions minus deletions gives $b'=b+\Delta b$. Each key $c_j$ stays at the same local position $j$, so retaining the local model $\widehat r$ leaves its residual unchanged:
\begingroup
\predisplaypenalty=10000
\begin{equation}
\begin{gathered}
c'_j=c_j,\qquad \widehat r'=\widehat r,\qquad b'=b+\Delta b,\\[2pt]
(b'+j)-(b'+\widehat r'(c'_j))=j-\widehat r(c_j),\\[2pt]
\max_j|j-\widehat r'(c'_j)|=\max_j|j-\widehat r(c_j)|\leq\varepsilon.
\end{gathered}
  \label{eq:app-reuse-residual}
\end{equation}
\endgroup

Hence the same stored error remains valid. Replacement arrays with changed entries are split into model segments and fitted against their new local positions; both branches copy entries.
\end{proof}

\begin{algorithm}[tb]
  \caption{MergeAndFit$(W)$ for a property view}
  \label{alg:app-merge}
  \small
  \begin{algorithmic}[1]
    \Require View $W=(A,M,H,D)$; stored segment limit $L_{\mathrm p}$
    \State $A'\gets$ empty array; $M'\gets\varnothing$
    \State Maintain an iterator over $D$ in $(c,i_x)$ order
    \If{$A$ is empty}
      \State Append all entries of $D$ to $A'$
      \State $M'\gets$ fit $A'$ in segments of at most $L_{\mathrm p}$ entries
      \State \Return $(A',M')$
    \EndIf
    \For{each old segment in base order}
      \State Take unassigned entries of $D$ no greater than the old segment's last entry in $(c,i_x)$ order
      \State For the last old segment, take all remaining entries of $D$
      \State Use the current end of $A'$ as the replacement entries' offset
      \If{no old identifier is in $H$ and no pending entry was taken}
        \State Copy the old segment's entries to $A'$
        \State Append its model to $M'$ with the new offset
      \Else
        \State Retain old entries whose identifiers are not in $H$
        \State Merge retained and taken entries in $(c,i_x)$ order into $A'$
        \State Divide the appended entries into segments of length at most $L_{\mathrm p}$
        \State Fit each nonempty segment and append its model to $M'$
      \EndIf
    \EndFor
    \State \Return $(A',M')$
  \end{algorithmic}
\end{algorithm}

Adjacency consolidation merges base and buffered references, rejects inactive/nonincident edges, and clears the buffer. Every live edge retains both endpoint references, preserving Equation~\ref{eq:app-adjacency-coverage}.

\subsection{Candidate Membership and Coordinates}
\label{app:candidate-maintenance}

After updating property views, we must also preserve the candidate access used by graph-distance queries. For current query scope $\mathcal O$, let $K$ be the set of identifier--coordinate pairs represented by the candidate base entries and searchable pending changes. Complete coverage requires
\begin{equation}
K=\{(i_o,z(o)):o\in\mathcal O\}.
  \label{eq:app-candidate-state}
\end{equation}

For addition, removal, or a coordinate change of vertex $o$, let $\mathcal O'$ and $z'$ denote the resulting scope and coordinate map. Remove any old pair for identifier $i_o$, then include $(i_o,z'(o))$ exactly when $o\in\mathcal O'$. Every other pair is unchanged, so
\begin{equation}
K'=\{(i_o,z'(o)):o\in\mathcal O'\}.
  \label{eq:app-candidate-state-preserved}
\end{equation}

Cancelling an older pending change for $i_o$ before inserting its replacement realizes this set transition. The current entry is stored either in the rebuilt partition's base array or as a searchable pending entry. Deleting a vertex from graph $G$ also removes it from query scope $\mathcal O$; adding an existing vertex to $\mathcal O$ changes only membership.

A partition box used for candidate skipping, or a group box used for a distance bound, must enclose the current coordinates of the vertices it represents. For the corresponding nonempty vertex set $X'\subseteq\mathcal O$, the requirement is
\begin{equation}
\{z(o):o\in X'\}\subseteq\operatorname{box}(X').
  \label{eq:app-box-invariant}
\end{equation}

Insertions and coordinate changes enlarge or rebuild boxes to restore this inclusion. Deletions only shrink the enclosed set, so an unchanged larger box remains valid. A coordinate outside the stored encoding domain triggers re-encoding and refitting. Pending entries remain searchable until the rebuilt base arrays replace the old arrays. These steps preserve the premises of Proposition~\ref{prop:app-candidate-access} and Lemma~\ref{lem:app-geometric-bound}.

\subsection{Distance Bounds and Topology-Dependent State}
\label{app:bound-maintenance}

Current candidates alone do not preserve distance bounds after edge changes. Let $E_\Delta$ contain inserted edges and current edges whose weights or endpoint coordinates changed, with each edge written as $e=(i_e,u,v)$. Section~\ref{sec:maintenance} updates geometric factor $\gamma$ over all affected positive-length edges:
\begin{equation}
\gamma'=\min\!\left(\{\gamma\}\cup
\left\{\frac{w'(e)}{\|z'(u)-z'(v)\|_2}:
\begin{array}{l}e\in E_\Delta,\\z'(u)\ne z'(v)\end{array}\right\}\right).
  \label{eq:app-scale-update-recall}
\end{equation}

The minimum gives $\gamma'\leq\gamma$. Zero-length edges need no ratio because their geometric lower bound is zero.

\begin{lemma}[Preservation of the geometric bound]
\label{lem:app-scale-maintenance}
Suppose the old factor $\gamma\geq0$ satisfies Equation~\ref{eq:app-edge-bound-recall}. The updated factor $\gamma'$ in Equation~\ref{eq:app-scale-update-recall} then satisfies $w'(e)\geq\gamma'\|z'(u)-z'(v)\|_2$ for every current edge $e=(i_e,u,v)\in E'$.
\end{lemma}

\begin{proof}
\textbf{(1) Changed positive-length edges.} Nonnegative ratios give $0\leq\gamma'\leq\gamma$. For affected edge $e=(i_e,u,v)\in E_\Delta$ with positive new geometric length,
\begin{equation}
\gamma'\leq\frac{w'(e)}{\|z'(u)-z'(v)\|_2}
\ \Longrightarrow\ w'(e)\geq\gamma'\|z'(u)-z'(v)\|_2.
  \label{eq:app-scale-preservation}
\end{equation}

\textbf{(2) Unchanged edges.} For every $e=(i_e,u,v)\in E'\setminus E_\Delta$, the old invariant gives
\begin{equation}
\begin{aligned}
w'(e)=w(e)&\geq\gamma\|z(u)-z(v)\|_2\\
 &=\gamma\|z'(u)-z'(v)\|_2\\
 &\geq\gamma'\|z'(u)-z'(v)\|_2.
\end{aligned}
  \label{eq:app-unchanged-edge-bound}
\end{equation}

\textbf{(3) Zero-length edges.} Nonnegative weights suffice:
\begin{equation}
\|z'(u)-z'(v)\|_2=0
\ \Longrightarrow\ \gamma'\|z'(u)-z'(v)\|_2=0\leq w'(e).
  \label{eq:app-zero-edge-bound}
\end{equation}

These cases cover every current edge. Deleted edges leave $E'$; a coordinate change includes all incident edges in $E_\Delta$.
\end{proof}

With no positive-length edges, zero or the previous valid factor is safe. Check later insertions before querying. A full edge scan may tighten $\gamma$ upward; finite-precision ratios must round downward to preserve the bound.

Stored model errors must enclose actual residuals. Property access can check keys and expand; candidate access requires the stored bounds of Lemma~\ref{lem:app-candidate-window} to contain every matching entry.

\begingroup
\emergencystretch=2em
\textbf{Current exact evaluation.} The topology-dependent state used to accelerate exact evaluation, such as ALT's cached landmark distances, depends on edges and weights (Section~\ref{sec:ranked-search}). Topology or weight changes invalidate affected state; ExactTopK$(G,q,C,k)$ in Algorithm~\ref{alg:topk} uses current-graph Dijkstra until rebuilding. Membership-only changes leave path distances unchanged. Coordinate-only changes also leave path distances unchanged but require the candidate and geometric repairs above.
\par\endgroup

Table~\ref{tab:app-preservation} collects the premises needed by the query proofs and the maintenance argument for each.

\begin{table}[tb]
  \caption{Query premises after a completed update.}
  \label{tab:app-preservation}
  \centering
  \small
  \begin{tabular}{@{}ll@{}}
    \toprule
    Required state & Preservation argument \\
    \addlinespace[3pt]
    \midrule
    \begin{tabular}[t]{@{}l@{}}Current entries $U$\\and adjacency\end{tabular} & Lemma~\ref{lem:app-update-visibility} \\
    \addlinespace[3pt]
    \begin{tabular}[t]{@{}l@{}}$U$ after consolidation;\\reused model errors\end{tabular} & Lemma~\ref{lem:app-merge} \\
    \addlinespace[3pt]
    \begin{tabular}[t]{@{}l@{}}Current candidate pairs $K$;\\enclosing boxes\end{tabular} & Appendix~\ref{app:candidate-maintenance} \\
    \addlinespace[3pt]
    Current edge bound $\gamma$ & Lemma~\ref{lem:app-scale-maintenance} \\
    \addlinespace[3pt]
    Exact current distances & \begin{tabular}[t]{@{}l@{}}Valid topology-dependent state\\or current-graph Dijkstra\end{tabular} \\
    \addlinespace[3pt]
    \bottomrule
  \end{tabular}
\end{table}

\begin{theorem}[Query correctness after maintenance]
\label{thm:app-dynamic}
Starting from BuildGLI$(G,\mathcal F)$ in Algorithm~\ref{alg:build}, a valid candidate index, and a factor $\gamma$ satisfying the current-edge bound, any finite sequence of supported completed updates and consolidations preserves the hypotheses of Theorem~\ref{thm:app-property}, Proposition~\ref{prop:app-composition}, and Theorem~\ref{thm:app-knn}.
\end{theorem}

\begin{proof}
\textbf{Initialization.} BuildGLI establishes current records, adjacency, and view entries; the valid candidate index and factor $\gamma$ establish the remaining premises in Table~\ref{tab:app-preservation}.

\textbf{Inductive step.} Assume those premises before the next operation. Lemma~\ref{lem:app-update-visibility} handles a pending property/structural change, and Lemma~\ref{lem:app-merge} handles consolidation. Appendix~\ref{app:candidate-maintenance} preserves candidate and box coverage; Lemma~\ref{lem:app-scale-maintenance} repairs the edge bound. Invalid topology-dependent state is bypassed by current-graph Dijkstra. Thus every required premise holds again before the next query. Starting from initialization and applying this step after each completed operation proves the claim for every finite sequence.
\end{proof}

\section{Complexity Analysis}
\label{app:complexity}

In this appendix, we derive the construction, query, and maintenance bounds for Sections~\ref{sec:construction}--\ref{sec:maintenance}. Keys and records have bounded size; hash operations take expected constant time and ordered-set operations logarithmic time. All counts include entries examined and rejected. Stored identifiers of deleted edges are counted until adjacency consolidation removes them. We use $\log(2+n)$ where needed to include constant work on empty structures.

\subsection{Construction and Space}
\label{app:construction-costs}

\textbf{Graph storage and views.} Let $\mathcal W$ contain all global/configured local views $W=(A,M,H,D)$, initially with $H=D=\varnothing$. Construction size $N$ counts vertex records, edge records, two adjacency references per edge, and view entries:
\begingroup
\predisplaypenalty=10000
\begin{equation}
N=|V|+3|E|+\sum_{W\in\mathcal W}|A|.
  \label{eq:app-index-size-recall}
\end{equation}
\endgroup

Algorithm~\ref{alg:build} sorts each view's entries once. Because $|A|\leq N$, the total sorting work is at most $N\log(2+N)$. Each entry participates in one endpoint fit and one residual check, so all fitting and graph-storage work is expected $O(N)$. Consequently,
\begin{equation}
\begin{gathered}
\sum_{W\in\mathcal W}|A|\log(2+|A|)\leq N\log(2+N),\\[2pt]
T_{\mathrm{build,property}}=O(N\log(2+N)).
\end{gathered}
  \label{eq:app-property-build}
\end{equation}

There is at most one model per base entry. The references used to find views add at most one entry per view. Records, adjacency, view entries, and models therefore occupy $O(N)$ space for fixed fields. This proves the construction bound stated in Section~\ref{sec:construction}.

\textbf{Candidate index.} Let $n_{\mathrm b}=\sum_j n_j$ count base entries across Morton-prefix partitions, with $n_j$ in partition $j$. Fixed bit depth makes encoding constant time per entry. Recursive fitting scans before accepting or halving a segment, so its worst-case time $T(n)$ satisfies $T(0),T(1)=O(1)$ and
\begin{equation}
T(n)\leq T(\lfloor n/2\rfloor)+T(\lceil n/2\rceil)+O(n)\quad(n\geq2).
  \label{eq:app-fit-recurrence}
\end{equation}

After $j$ halvings, each segment has at most $\lceil n/2^j\rceil$ entries, so recursion has at most $\lceil\log_2 n\rceil$ levels below the root. Segments at the same level contain disjoint subsets of the original $n$ entries; fitting all of them therefore costs $O(n)$ at that level. Summing over levels gives
\begingroup
\predisplaypenalty=10000
\begin{equation}
T(n)\leq\sum_{j=0}^{\lceil\log_2 n\rceil}O(n)=O(n\log(1+n))\quad(n\geq1).
  \label{eq:app-fit-level-sum}
\end{equation}
\endgroup

The partitions contain disjoint base entries, so $\sum_j n_j=n_{\mathrm b}$ and $n_j\leq n_{\mathrm b}$. Sorting and recursive fitting thus cost $O(n_{\mathrm b}\log(2+n_{\mathrm b}))$ in total. Initializing coordinates and the edge factor $\gamma$ scans vertices and edges once. The candidate index, including these geometric bounds, therefore has construction cost
\begin{equation}
T_{\mathrm{build,candidate}}
 =O\!\left(|V|+|E|+n_{\mathrm b}\log(2+n_{\mathrm b})\right).
  \label{eq:app-candidate-build}
\end{equation}

\textbf{Optional ALT state.} Computing distances from a fixed number of landmark vertices runs a fixed number of shortest-path searches. Each binary-heap search costs $O((|V|+|E|)\log(2+|V|+|E|))$ and stores one distance per vertex. The road implementation may first replace degree-two chains by weighted edges. It visits each chain once, creates at most linearly many edges, and sorts their adjacency lists; this preparation fits the same time bound and uses linear space. Thus constructing ALT state has a concrete bound:
\begin{equation}
T_{\mathrm{build,ALT}}
 =O\!\left((|V|+|E|)\log(2+|V|+|E|)\right).
  \label{eq:app-alt-build}
\end{equation}

At initial construction, $n_{\mathrm b}=|\mathcal O|\leq|V|\leq N$. Adding the candidate index and fixed-landmark ALT state to Algorithm~\ref{alg:build} therefore preserves expected $O(N\log(2+N))$ total construction time and $O(N)$ space. This bound includes constructing the optional state; loading an existing cache does not require repeating those searches.

\textbf{Space after updates.} Let $n_{\mathrm g}$ count stored vertex records, edge records, and adjacency identifiers, including buffered identifiers and identifiers of deleted edges awaiting consolidation. Nonempty model segments give $|M|\leq|A|$; at most one live pending entry per changed identifier gives $|D|\leq|H|$. The property index therefore occupies
\begin{equation}
\begin{aligned}
S_{\mathrm{property}}
 &=O\!\left(n_{\mathrm g}+\sum_{W\in\mathcal W}(|A|+|M|+|H|+|D|)\right)\\
 &=O\!\left(n_{\mathrm g}+\sum_{W\in\mathcal W}(|A|+|H|)\right).
\end{aligned}
  \label{eq:app-property-space}
\end{equation}

\subsection{Property Queries and Composed Operations}
\label{app:query-costs}

For one property boundary, let $s$ be the number of entries in the final checked probe. Each expansion doubles a positive radius, so at most logarithmically many radii fit before reaching width $s$ or the full array. Binary refinement halves the remaining insertion-position interval (Appendix~\ref{app:boundaries}). Therefore
\begin{equation}
\begin{aligned}
\#\text{expansions}&\leq1+\lceil\log_2(1+s)\rceil,\\
\#\text{refinement comparisons}&\leq\lceil\log_2(1+s)\rceil.
\end{aligned}
  \label{eq:app-boundary-work}
\end{equation}

For both boundaries use the larger $s$. Before rejecting stale or nonmatching entries, the base scan $[r_{\mathrm{lo}},r_{\mathrm{hi}})$ and delta range $[c_{\mathrm{lo}},c_{\mathrm{hi}}]$ contribute
\begin{equation}
n_{\mathrm{scan}}=r_{\mathrm{hi}}-r_{\mathrm{lo}}+
|\{(c,i_x)\in D:c_{\mathrm{lo}}\leq c\leq c_{\mathrm{hi}}\}|.
  \label{eq:app-physical-scan-count}
\end{equation}

Adding model selection, ordered-delta lookup, and expected constant-time checks per scanned entry yields
\begin{equation}
\begin{split}
T_{\mathrm{property}}=O\bigl(&\log(1+|M|)+\log(1+s)\\
 &+\log(1+|D|)+n_{\mathrm{scan}}\bigr).
\end{split}
  \label{eq:app-property-cost}
\end{equation}

For nonempty $A$, the position models satisfy ${|M|\leq|A|}$; the probe width satisfies ${s\leq|A|}$. Substitution gives expected worst-case time $O(\log(1+|A|+|D|)+n_{\mathrm{scan}})$. Encoding collisions can increase $n_{\mathrm{scan}}$ without changing answers.

An unindexed input scope $X$ adds expected $O(|X|)$ time/space for a membership hash set. For result set $R$, counting returns $|R|$; returning identifiers uses $O(|R|)$ space and, if ordered output is required, $O(|R|\log(1+|R|))$ sorting time.

\textbf{Traversal and ranking.} Section~\ref{sec:composition} analyzes traversal by vertex visits and adjacency reads. Let $n_{\mathrm{visit}}$ count vertices reached from starting vertices $S$, and $n_{\mathrm{adj}}$ count examined adjacency identifiers, including those rejected by current-record or label checks. Equation~\ref{eq:app-hop-recurrence} removes previously visited vertices from every new frontier $F_j$, so each reached vertex is expanded at most once. Executing $h$ recurrence rounds adds $O(h)$ work. With expected constant-time visited-set checks, frontier expansion therefore costs
\begin{equation}
\sum_{j=0}^{h-1}|F_j|\leq n_{\mathrm{visit}},\qquad
T_{\mathrm{hop}}=O(h+n_{\mathrm{visit}}+n_{\mathrm{adj}}).
  \label{eq:app-composition-cost}
\end{equation}

For one- and two-hop requests, $h$ is constant, giving the linear scanning bound in Section~\ref{sec:composition}. The current graph-operation interface additionally sorts the incident-edge lists it builds; ordered result output also requires sorting. These lists contain at most $n_{\mathrm{adj}}+n_{\mathrm{visit}}$ entries in total, so their sorting gives the complete expected bound
\begin{equation}
O\!\left(h+(n_{\mathrm{visit}}+n_{\mathrm{adj}})
\log(2+n_{\mathrm{visit}}+n_{\mathrm{adj}})\right).
  \label{eq:app-hop-materialization}
\end{equation}

If property selection supplies $S$, add its cost to traversal; incident-edge range selection uses Equation~\ref{eq:app-property-cost} with constant-time endpoint checks. For the general top-$k$ operation in Section~\ref{sec:ranked-search}, let $t_\sigma(x)$ be the cost of evaluating score $\sigma(x)$. Evaluating every $x\in X$ and sorting by score then identifier gives
\begin{equation}
T_{\mathrm{rank}}=O\!\left(\sum_{x\in X}t_\sigma(x)+|X|\log(2+|X|)\right).
  \label{eq:app-ranking-cost}
\end{equation}

Constant-time scores give $O(|X|\log(2+|X|))$. Graph-distance scores use the shared shortest-path search analyzed next rather than a separate full search for every vertex.

\subsection{Candidate Access and Exact Distance Work}
\label{app:candidate-costs}
\suppressfloats[t]

We first bound one AccessCandidates$(\mathcal O,Q)$ call from Section~\ref{sec:guided-access}, then combine candidate access with exact evaluation in Algorithm~\ref{alg:topk}. Table~\ref{tab:app-candidate-work} contains the physical sizes used below. The stored bit depth $B$ is the number of bits per coordinate defined in Appendix~\ref{app:morton}.

\textbf{Grid intervals.} The recursive grid in Algorithm~\ref{alg:app-morton} has $4^j$ cells at depth $j$ and maximum depth $B$. At most one interval is emitted per visited cell. Therefore the cell count, the number of intervals before coalescing, and the size of the coalesced set $\mathcal I$ are all at most $(4^{B+1}-1)/3$. Sorting the emitted intervals and coalescing them costs
\begin{equation}
T_{\mathrm{intervals}}=O\!\left(4^B\log(2+4^B)\right)=O(B4^B).
  \label{eq:app-candidate-cost}
\end{equation}

\textbf{Partition access.} For a fixed interval $I\in\mathcal I$, enumerate the partitions and their model segments. Partition $j$ has $n_j$ base entries; its nonempty segments have lengths $L$ summing to $n_j$. Each segment takes at most $O(\log(1+L))$ boundary comparisons and $O(L)$ entry reads. Since $\log(1+L)\leq L$, all work for this interval is $O(n_{\mathrm{part}}+n_{\mathrm b})$. A whole-partition read costs at most the same amount. Scanning pending changes once adds $O(n_{\mathrm d})$. With expected constant-time membership and deduplication checks, this yields
\begin{equation}
T_{\mathrm{access}}=O\bigl(B4^B+(1+|\mathcal I|)(n_{\mathrm{part}}+n_{\mathrm b})+n_{\mathrm d}\bigr).
  \label{eq:app-routing-cost}
\end{equation}

\begin{table}[tb]
  \caption{Physical sizes for candidate access and exact evaluation.}
  \label{tab:app-candidate-work}
  \centering
  \small
  \begin{tabular}{@{}ll@{}}
    \toprule
    Quantity & Meaning \\
    \midrule
    $n_{\mathrm b}$ & Entries in candidate base arrays \\
    $n_{\mathrm d}$ & Pending candidate changes \\
    $n_{\mathrm{part}}$ & Stored Morton-prefix partitions \\
    $n_{\mathrm g}$ & \begin{tabular}[t]{@{}l@{}}Stored graph records and\\adjacency identifiers\end{tabular} \\
    \bottomrule
  \end{tabular}
\end{table}

\begin{samepage}
All partitions use the same stored prefix length and have distinct prefixes, so $n_{\mathrm{part}}\leq4^B$. For fixed $B$, the interval and partition counts are constants, giving the expected worst-case bound below. Its constant depends on $B$; the preceding formula retains that dependence when $B$ varies.
\begin{equation}
T_{\mathrm{access}}=O(1+n_{\mathrm b}+n_{\mathrm d})\qquad(B\text{ fixed}).
  \label{eq:app-access-final}
\end{equation}
\end{samepage}

\textbf{Error and scan size.} A small model error narrows boundary uncertainty, but does not bound the number of matches. Subtracting the endpoints of the inclusive probe in Equation~\ref{eq:app-candidate-span-recall} and adding one gives its width before clipping:
\begin{equation}
\lceil\widehat r(c_{\mathrm{hi}})\rceil-\lfloor\widehat r(c_{\mathrm{lo}})\rfloor+\varepsilon_L+\varepsilon_R+1.
  \label{eq:app-probe-width}
\end{equation}

For a segment of $L$ consecutive keys, a perfect fit has $\varepsilon_L=\varepsilon_R=0$, $\widehat r(c_0)=0$, and $\widehat r(c_{L-1})=L-1$. When the query covers the segment, Equation~\ref{eq:app-probe-width} gives
\begin{equation}
\lceil L-1\rceil-\lfloor0\rfloor+0+0+1=L.
  \label{eq:app-zero-error-full-scan}
\end{equation}

The query therefore scans all $L$ entries even though the model error is zero.

\textbf{Exact evaluation.} We analyze ExactTopK$(G,q,C,k)$ in Algorithm~\ref{alg:topk}, using the current-graph Dijkstra evaluator proved in Appendix~\ref{app:exactness}. Let $n_{\mathrm{heap}}$ count all entries inserted into its binary heap, including the initial entry for $q$. Every successful edge relaxation inserts at most one entry. Each entry is removed at most once. Initializing vertex distances or candidate marks costs $O(n_{\mathrm g})$.

Each settled vertex scans its stored outgoing identifiers once. Distinct edges with the same endpoints are counted separately. An identifier left after edge deletion still incurs a current-record check, even though it causes no relaxation. Each scanned identifier can add at most one heap entry. All scanned identifiers are included in $n_{\mathrm g}$, so
\begin{equation}
n_{\mathrm{heap}}\leq1+n_{\mathrm g}.
  \label{eq:app-lazy-heap-work}
\end{equation}

Equation~\ref{eq:app-lazy-heap-work} bounds both the heap size and total heap operations by $O(1+n_{\mathrm g})$. Each operation therefore costs $O(\log(2+n_{\mathrm g}))$. Sorting reachable vertices of $C$ by distance and identifier costs $O(|C|\log(2+|C|))$. Because $C\subseteq V$ and $|V|\leq n_{\mathrm g}$, this sorting term is absorbed by the graph-search bound:
\begin{equation}
\begin{split}
T_{\mathrm{exact}}(C)
 &=O\!\left(n_{\mathrm g}\log(2+n_{\mathrm g})+|C|\log(2+|C|)\right)\\
 &=O\!\left(n_{\mathrm g}\log(2+n_{\mathrm g})\right).
\end{split}
  \label{eq:app-exact-cost}
\end{equation}

\textbf{Complete query.} Algorithm~\ref{alg:topk} makes at most $t_{\max}$ candidate-access calls and $t_{\max}+1$ exact-evaluation calls, including the full-scope fallback. Applying the preceding bounds to every call gives
\begin{equation}
T_{\mathrm{query}}=O\bigl(t_{\max}(1+n_{\mathrm b}+n_{\mathrm d})
+(t_{\max}+1)n_{\mathrm g}\log(2+n_{\mathrm g})\bigr).
  \label{eq:app-knn-cost}
\end{equation}

With fixed $B$ and $t_{\max}$, the result is
\begin{equation}
T_{\mathrm{query}}=O\!\left(1+n_{\mathrm b}+n_{\mathrm d}+n_{\mathrm g}\log(2+n_{\mathrm g})\right).
  \label{eq:app-query-final}
\end{equation}

Thus a query may scan the entire candidate index and explore the entire current graph. Learned predictions and safe stopping reduce the work performed on a particular query; they do not give a sublinear worst-case guarantee. The bound includes rejected entries, heap work, initialization, repeated rounds, and fallback.

Full-scope access uses one candidate enumeration and one exact evaluation, and satisfies the same bound. The implementation's group-wise path sorts partition bounds and pending vertices, reads each group at most once, and attempts at most two exact evaluations before returning or entering the bounded-round path. Its sorting adds $O(n_{\mathrm{part}}\log(2+n_{\mathrm{part}})+n_{\mathrm d}\log(2+n_{\mathrm d}))$. For fixed $B$, and at most one pending change per stored vertex ($n_{\mathrm d}\leq n_{\mathrm g}$), this term is absorbed by Equation~\ref{eq:app-query-final} when exact evaluation uses the stated Dijkstra evaluator.

\subsection{Maintenance and Amortization}
\label{app:maintenance-costs}

For one view $W=(A,M,H,D)$, a pending write replaces one hash-map value and at most one ordered-delta entry. MergeAndFit$(W)$ in Algorithm~\ref{alg:app-merge} returns merged base array $A'$ and position models $M'$; the caller then clears $H,D$. The merge reads every old and pending entry once. The changed replacement arrays $A'_j$ together contain at most $|A|+|D|$ entries, and fitting their new segments is linear in that total. Since $|D|\leq|H|$,
\begin{equation}
\begin{aligned}
T_{\mathrm{pending}}&=O(\log(2+|H|)),\\
T_{\mathrm{merge}}&=O(|A|+|H|).
\end{aligned}
  \label{eq:app-maintenance-components}
\end{equation}

Reused models save fitting but not copying. Direct updates to a packed sorted array may instead shift $\Theta(|A|)$ entries per change.

\textbf{Amortized cost per change.} We divide a sequence's total work by its number of changes. Consider one view with initially empty $H,D$, an integer merge threshold $\theta\geq1$, and $n_{\mathrm{chg}}\geq1$ identifier changes. Let $N_W$ be the maximum of $|A|+|H|$ over the sequence, $n_{\mathrm{merge}}$ the number of automatic merges, and $n_{\mathrm{req}}$ the number of requested consolidations. Each automatic merge requires $\theta$ distinct changed identifiers since the preceding consolidation, so
\begin{equation}
n_{\mathrm{merge}}\leq\left\lfloor\frac{n_{\mathrm{chg}}}{\theta}\right\rfloor.
  \label{eq:app-merge-count}
\end{equation}

Between automatic merges, $|H|\leq\theta$, so each pending write costs expected $O(\log(1+\theta))$. Every automatic or requested consolidation costs $O(N_W)$. Using Equation~\ref{eq:app-merge-count} for the merge count gives
\begingroup
\predisplaypenalty=10000
\begin{equation}
T_{\mathrm{updates}}=O\!\left(n_{\mathrm{chg}}\log(1+\theta)
+\left(\frac{n_{\mathrm{chg}}}{\theta}+n_{\mathrm{req}}\right)N_W\right).
  \label{eq:app-view-update-total}
\end{equation}
\endgroup

Repeated changes to one identifier can only reduce the number of automatic merges. Dividing the total bound by $n_{\mathrm{chg}}$ gives the expected amortized cost per identifier change:
\begin{equation}
\frac{T_{\mathrm{updates}}}{n_{\mathrm{chg}}}
=O\!\left(\log(1+\theta)+N_W\left(\frac1\theta+\frac{n_{\mathrm{req}}}{n_{\mathrm{chg}}}\right)\right).
  \label{eq:app-view-update-amortized}
\end{equation}

The logarithmic term pays for ordered pending writes. The two rates multiplying $N_W$ account for automatic and requested consolidations. For a requested final merge, $n_{\mathrm{req}}=1$, so its per-change contribution is $N_W/n_{\mathrm{chg}}$ and can dominate a short batch. Complete batch measurements include this final merge.

A graph operation sums costs over all affected views and adds record, adjacency, and dependent-bound work. Vertex deletion visits incident edges; coordinate changes check incident edge ratios; adjacency consolidation is linear in rewritten references.

Candidate changes take a constant number of expected-$O(1)$ pending-hash operations. A partition contains $n_j$ base entries and at most $n_{\mathrm d}$ pending changes. Merging and refitting therefore cost $O((n_j+n_{\mathrm d})\allowbreak\log(2+n_j+n_{\mathrm d}))$ (Appendix~\ref{app:construction-costs}). Full re-encoding replaces $n_j$ by $n_{\mathrm b}$ in this bound. Fixed-landmark ALT rebuilding costs $O(n_{\mathrm g}\log(2+n_{\mathrm g}))$, including current-record and adjacency scans and the heap work of Equation~\ref{eq:app-exact-cost}. Each rebuild is charged to its triggering update; Equation~\ref{eq:app-view-update-amortized} covers property-view costs.

\section*{Use of Generative AI}
We used OpenAI Codex to help edit the manuscript, check notation, and draft and revise the proofs and complexity analysis in the appendices.

\end{document}